\documentclass[aps,prd,twocolumn,a4paper,superscriptaddress,10pt,floatfix]{revtex4-2}
\usepackage{graphicx,multirow,latexsym}
\usepackage{hyperref}
\usepackage[british]{babel}
\usepackage{amsmath,amsmath}
\usepackage{xcolor}
\usepackage{ulem}
\begin{document}
\newcommand{\be}{\begin{equation}}
\newcommand{\ee}{\end{equation}}
\newcommand{\bq}{\begin{eqnarray}}
\newcommand{\eq}{\end{eqnarray}}
\title{Galactic constraints on dark matter forces}

\author{P. B. Barbosa}
\affiliation{Centro de Astrof\'{\i}sica da Universidade do Porto, Rua das Estrelas, 4150-762 Porto, Portugal}
\affiliation{Faculdade de Ci\^encias, Universidade do Porto, Rua do Campo Alegre, 4150-007 Porto, Portugal}
\author{E. Boero}
\affiliation{Facultad de Matem\'atica, Astronom\'{\i}a, F\'{\i}sica y Computaci\'on (FaMAF), Universidad Nacional de C\'ordoba, Medina Allende S/N, X5000HUA, C\'ordoba, Argentina}
\affiliation{Adagio Institute, Inc., Fort Lauderdale, Florida 33301, USA}
\author{S. Landau}
\affiliation{CONICET - Universidad de Buenos Aires, Instituto de F\'{\i}sica de  Buenos Aires (IFIBA). Buenos Aires, Argentina}
\author{A. Mart\'{\i}nez-Pedre\~no}
\affiliation{Facultat de Matem\`atiques i Estad\'{\i}stica, Universitat Polit\`ecnica de Catalunya, C. de Pau Gargallo, 08028 Barcelona, Catalunya, Spain}
\author{C. J. A. P. Martins}
\email{Carlos.Martins@astro.up.pt}
\affiliation{Centro de Astrof\'{\i}sica da Universidade do Porto, Rua das Estrelas, 4150-762 Porto, Portugal}
\affiliation{Instituto de Astrof\'{\i}sica e Ci\^encias do Espa\c co, Universidade do Porto, Rua das Estrelas, 4150-762 Porto, Portugal}
\author{M. T. Murphy}
\affiliation{Centre for Astrophysics and Supercomputing, Swinburne University of Technology, Hawthorn, Victoria 3122, Australia}
\date{\today}
\begin{abstract}
Astrophysical tests of the stability of nature's dimensionless fundamental couplings, such as the fine-structure constant, $\alpha$, and the proton-to-electron mass ratio, $\mu$, are among the most sensitive tests of our standard particle cosmology paradigm, and of possible extensions thereof. Here we rely on measurements of both couplings within our Galaxy to provide constraints on long range fifth forces which mainly couple to dark matter. We find that if only $\alpha$ data is used the current astrophysical constraints on the model's parameters are much weaker than local laboratory constraints, while if $\mu$ data is also used (under additional assumptions) the astrophysical constraints are significantly improved and become comparable to the laboratory ones. We also show how these constraints depend on the assumed dark matter profile,
\end{abstract}
\maketitle
%%%%%%%%%%%%%%%%%%%%%%%%%%%%%%%%%%%%%%%%%%%%%%%%%%%%%%%%%%%%%%%%%%%%%%%%%%
\section{\label{intro}Introduction}

The standard models of particle physics and cosmology developed over recent decades, while being remarkably successful frameworks, remain fundamentally incomplete and potentially flawed. Perhaps the most compelling evidence for physics beyond these models comes from indirect observations pointing to a `dark sector', encompassing both dark matter and dark energy. Experimental and observational tests of these standard paradigms and of additional physical mechanisms underlying possible extensions thereof, e.g. those involving scalar field couplings \cite{Taylor}, are therefore highly desirable.

A particularly significant challenge to the standard cosmological model is the Hubble tension: a discrepancy greater than $5\sigma$ between the Hubble constant derived from Cosmic Microwave Background observations \cite{Planck:2018vyg} and measurements using type Ia supernovae and Cepheids from the SH0ES collaboration \cite{2022ApJ...934L...7R}. Although unidentified systematic errors could account for this disagreement, the prospect that it signals new physics cannot be dismissed. Among alternative cosmological frameworks that successfully alleviate this tension are those in which the fundamental constants of nature exhibit spacetime variations \cite{Schoneberg,2023PhRvL.130p1003L}.

Astrophysical tests of the constancy of nature's dimensionless fundamental couplings, such as the fine-structure constant, $\alpha=e^2/4\pi\varepsilon_0\hbar c$, and the proton-to-electron mass ratio, $\mu=m_p/m_e$, provide highly sensitive probes of potential variations \cite{ROPP,Uzan}. Constraints from the Oklo natural nuclear reactor \cite{2015PhRvC..92a4319D} and from local measurements using atomic clocks are also competitive (although the former rely on modelling assumptions), with atomic clocks yielding the most stringent bounds \cite{Filzinger:2023zrs}.

Concerning dark energy, astrophysical and local measurements of $\alpha$ can be orders of magnitude more constraining, e.g. for tachyon fields, than traditional cosmological constraints on the dark energy equation of state \cite{Dias}, motivating an `alpha survey' as proposed by Peebles \cite{Peebles}. In this work we instead focus on dark matter, more specifically on the possible variations in $\alpha$ and $\mu$ sourced by the dark matter distribution  within our Galaxy.

Several astrophysical methods have been employed to probe potential variations in $\alpha$ and $\mu$ within our Galaxy. These include the ammonia inversion method \cite{Flambaum_2007PhRvL..98x0801F,Murphy_2008Sci...320.1611M}, methanol transition observations to constrain $\mu$ variation, which recently yielded a claimed detection \cite{Vorotyntseva1}, and the solar twin method \cite{MurphyG,Berke} to investigate spatial variations in $\alpha$.

Theories attempting to unify the four fundamental interactions, such as Kaluza-Klein theories, string theories, and related brane world theories, commonly predict that the fundamental constants of nature vary with space and time \cite{ROPP,Uzan}. Within these frameworks, variations of the fundamental constants are typically related to, and driven by, the dynamics of one or more scalar fields, with the specific relationships being model-dependent.

A model leading to long-range fifth forces which mainly couple to dark matter, which among other consequences is characterized by $\alpha$ variations as a function of the Galactocentric distance (reflecting the dark matter density profile) has been proposed by \citet{Davoudiasl}. In this work, we provide astrophysical constraints on this model, and compare them to the existing laboratory ones. The model can be directly constrained by measurements of $\alpha$, which are available at several Galactocentric distances in our Galaxy \cite{Hees,MurphyQ,Berke}, and at larger distances from the centres of high-redshift galaxies via quasar absorption line studies \cite{MurphyG}. With some further phenomenological assumptions, we can also include in the analysis some recent measurements of $\mu$ \cite{Vorotyntseva1,Vorotyntseva2,Vorotyntseva3} which, as will be seen, have a significant impact on the final constraints. Another model dependency concerns the assumed dark matter profile: our analysis includes two of these \cite{NFW,Burkert}, but the constraints turn out to not be particularly sensitive to this choice.

Throughout this work, the parameter $\log(Q)$ is understood as $\log_{10}(Q/\textrm{GeV}^{-2})$ and $\log(m_\phi)$ as $\log_{10}(m_\phi/\textrm{kpc}^{-1})$. Both of these parameters will be defined in the next section.

%%%%%%%%%%%%%%%%%%%%%%%%%%%%%%%%%%%%%%%%%%%%%%%%%%%%%%%%%%%%%%%%%%%%%%%%%%%%%%%
\section{\label{DGmodel}The Davoudiasl \& Giardino model}

In what follows, we outline the key features of the model investigated in this work \cite{Davoudiasl}. We consider a light scalar field $\phi$ that couples to dark matter (modeled as a Dirac fermion) and to electrically charged unstable Standard Model fermions, such as the muon, thereby inducing spacetime variations of fundamental couplings. The equation of motion for the scalar field is then
\be\label{bvp}
(\Box+m^2_\phi) \phi = - g_X{\bar X}X\,,
\ee
where $X$ is the dark matter field, $g_X$ its coupling and $m_\phi$ the mass of the scalar field. For a static dark matter distribution whose characteristic scale is large, one approximately has
\be
\phi\approx - \frac{g_Xn_X}{m^2_\phi}\,,
\ee
where $n_X$ denotes the dark matter number density. Focusing our attention on galactic scales, this highlights the importance of the assumed dark matter profile. Importantly, threshold effects lead to variations of the fine-structure constant
\be
\frac{\Delta\alpha}{\alpha}=\frac{2\alpha}{3\pi}\ln{\left(1+\frac{g_\mu}{m_\mu}\phi\right)}\,,
\ee
where $m_\mu$ and $g_\mu$ are the muon mass and coupling (not to be confused with the proton-to-electron mass ratio, to be considered in the latter part of this work). In the case of our Galaxy and in the previously mentioned static limit, we therefore expect $\alpha$ to depend on the Galactocentric distance through its dependence on the dark matter number density. The above expressions suggest that the physically relevant parameters are the charge to mass ratios of the dark matter and muon, and indeed only the product of the two can be constrained by the astrophysical data under consideration, so for convenience we define
\be \label{eq:def-Q}
Q=-\frac{g_\mu}{m_\mu}\frac{g_X}{m_X}\,.
\ee
Experimentally we must have $|g_\mu|\lesssim10^{-19}$ \cite{Berge,Fayet,Fiorillo}, while for the dark matter, considering masses around $m_X\sim1$ GeV, one can estimate $|g_X|\lesssim10^{-19}$. Together, these lead to an approximate local experimental constraint $Q\lesssim10^{-38}\,{\rm GeV}^{-2}$.

Following \cite{Davoudiasl}, we explore the impact of the choice of the dark matter density profile by considering the Navarro-Frenk-White (NFW) and Burkert profiles \cite{NFW,Burkert}, 
\begin{subequations}
\bq
\rho_{NFW}(r)&=&\frac{\rho_N}{(r/R)(1+r/R)^2}\\
\rho_{Bur}(r)&=&\frac{\rho_B}{(r/r_c)[1+(r/r_c)^2]}\,,
\eq
\end{subequations}
where $R=20$ kpc, $r_c=10$ kpc and $r$ is the Galactocentric distance. Considering a Solar System Galactocentric distance of $8.2$ kpc \cite{Abuter} and a local dark matter density $\rho(8.2\, {\rm kpc})=0.3\, {\rm GeV/cm}^3$ leads to
\begin{subequations}
\bq
\rho_{N}&=&0.2445\, {\rm GeV/cm}^3\\
\rho_{B}&=&0.9131\, {\rm GeV/cm}^3\,.
\eq
\end{subequations}

Solving Eq. (\ref{bvp}) is a boundary value problem, since we expect the field to vanish at infinity and its derivative to vanish at the center of the Galaxy. Thus computationally one can directly find $\Delta\alpha_\infty/\alpha_\infty=(\alpha(r)-\alpha_\infty)/\alpha_\infty$, but observationally the operative parameter is $\Delta\alpha/\alpha=(\alpha(r)-\alpha_0)/\alpha_0$, where $\alpha_0$ is the local laboratory value; one must therefore convert the former into the latter.

%%%%%%%%%%%%%%%%%%%%%%%%%%%%%%%%%%%%%%%%%%%%%%%%%%%%%%%%%%%%%%%%%%%%%%%%%%%%%%
\begin{figure*}
\centering
\includegraphics[width=0.32\textwidth,keepaspectratio]{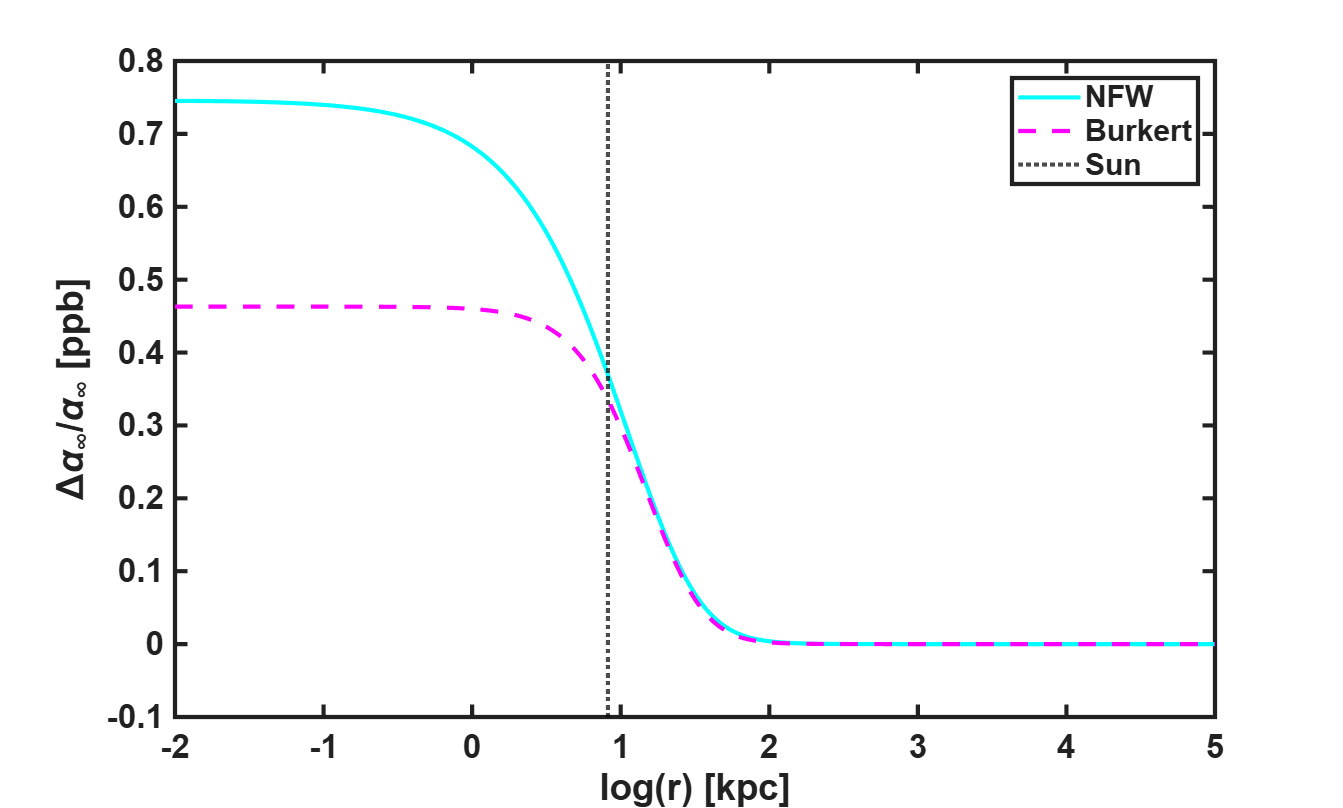}
\includegraphics[width=0.32\textwidth,keepaspectratio]{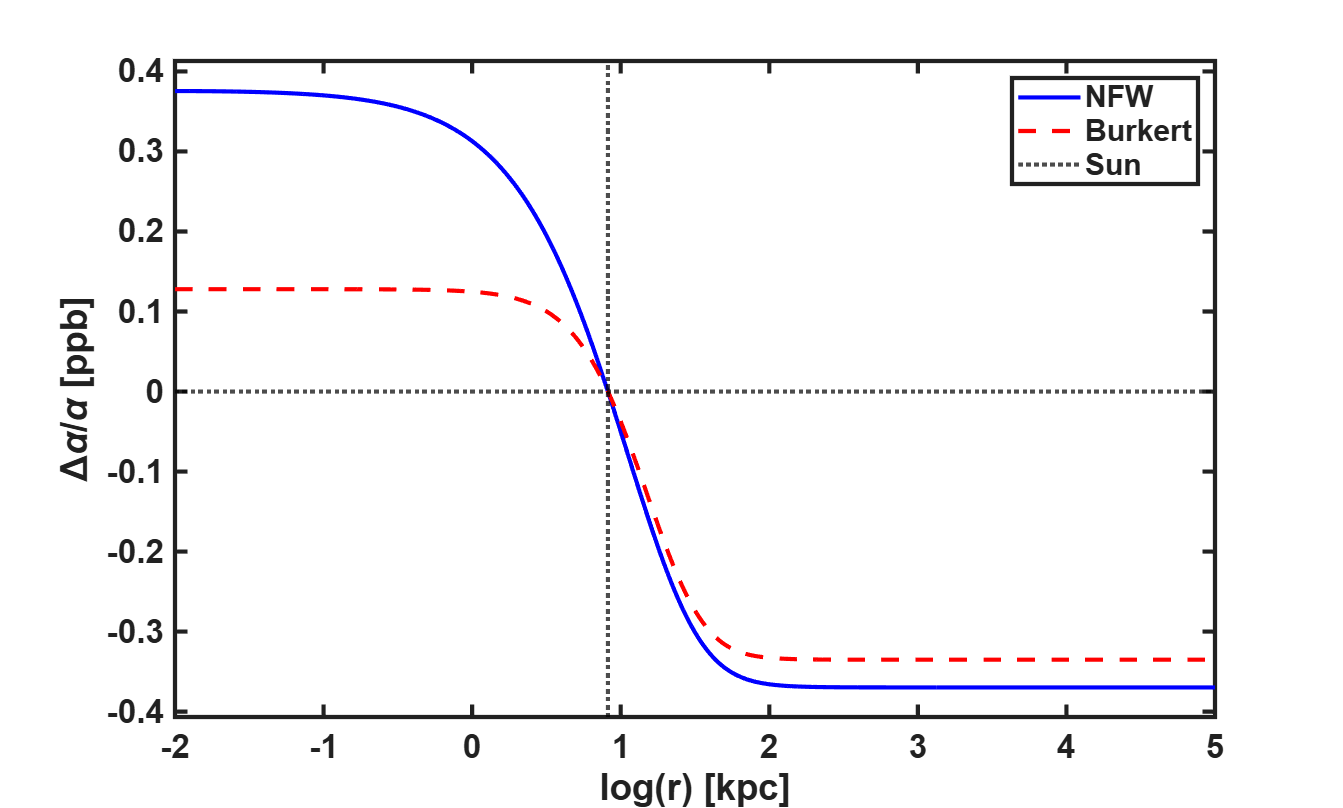}
\includegraphics[width=0.32\textwidth,keepaspectratio]{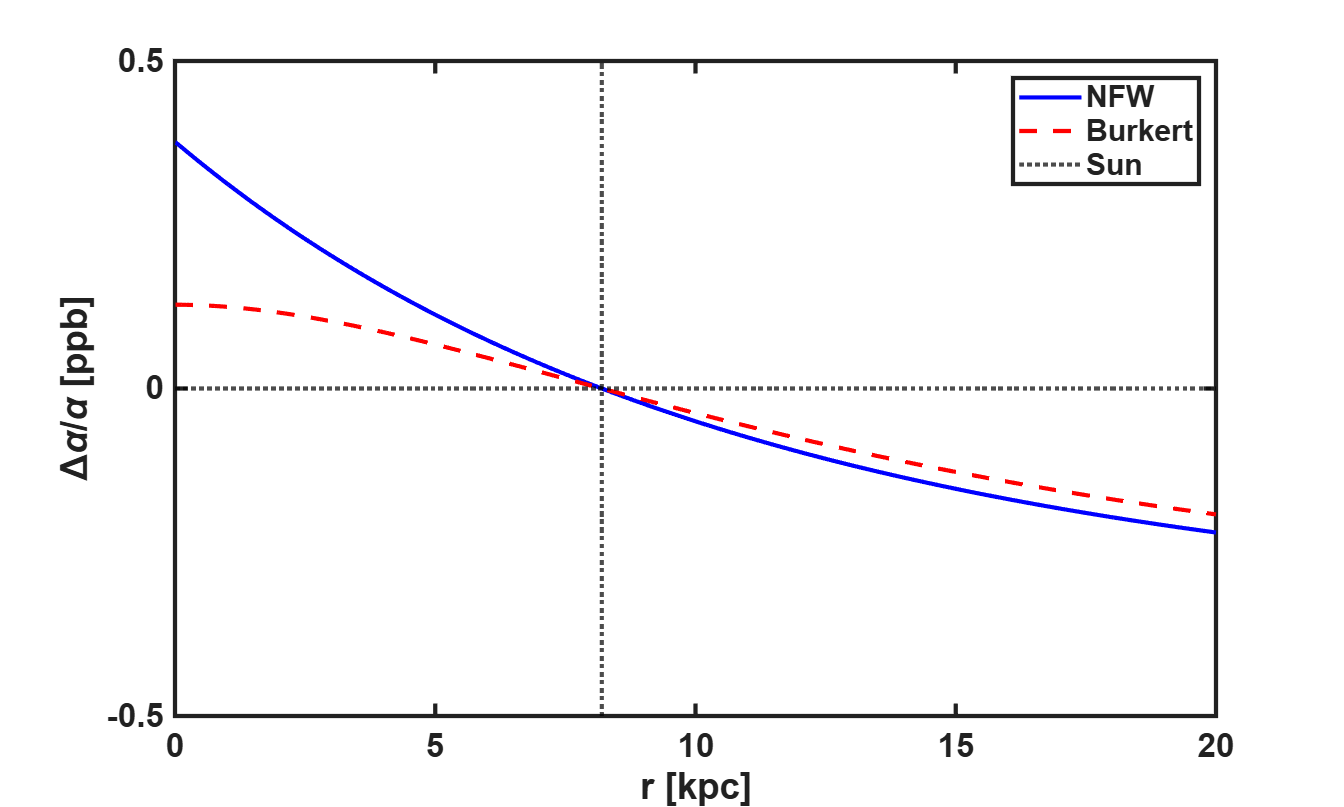}
\includegraphics[width=0.32\textwidth,keepaspectratio]{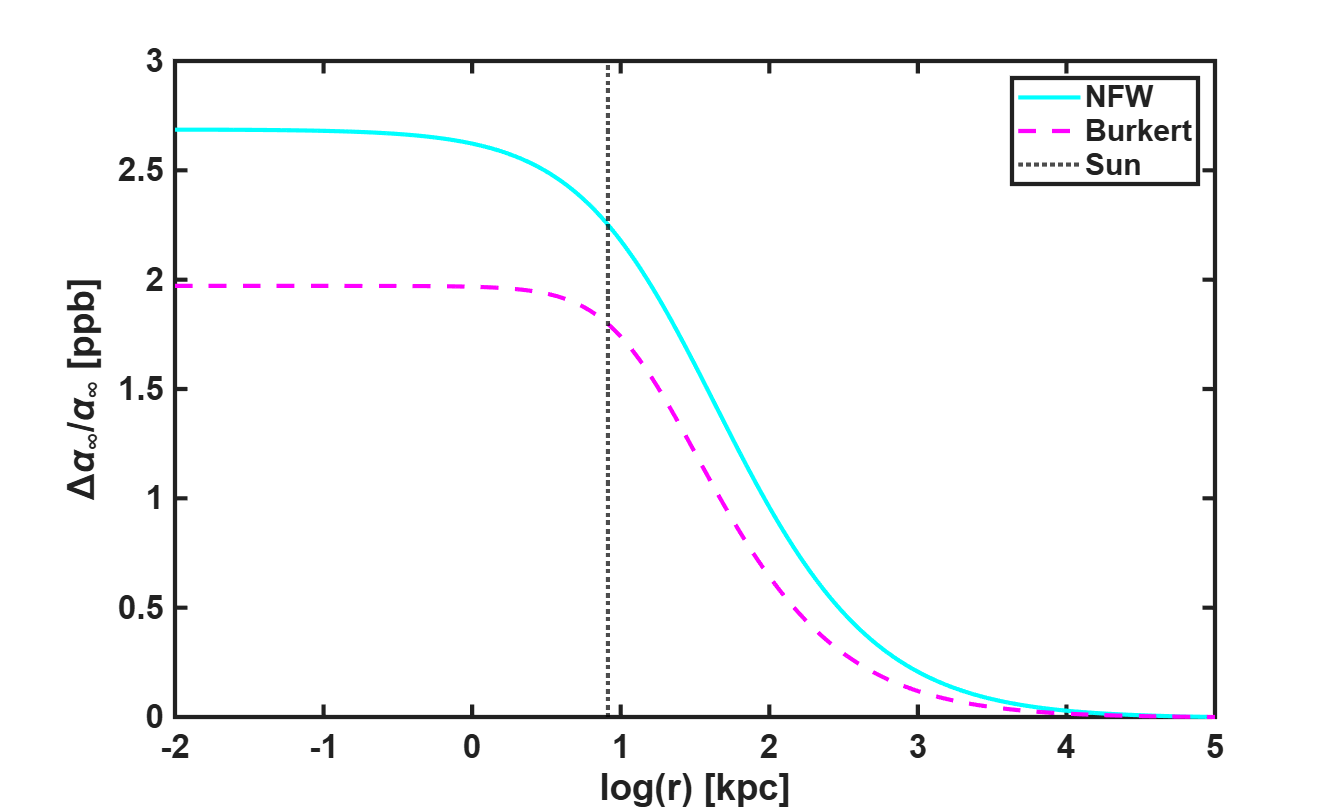}
\includegraphics[width=0.32\textwidth,keepaspectratio]{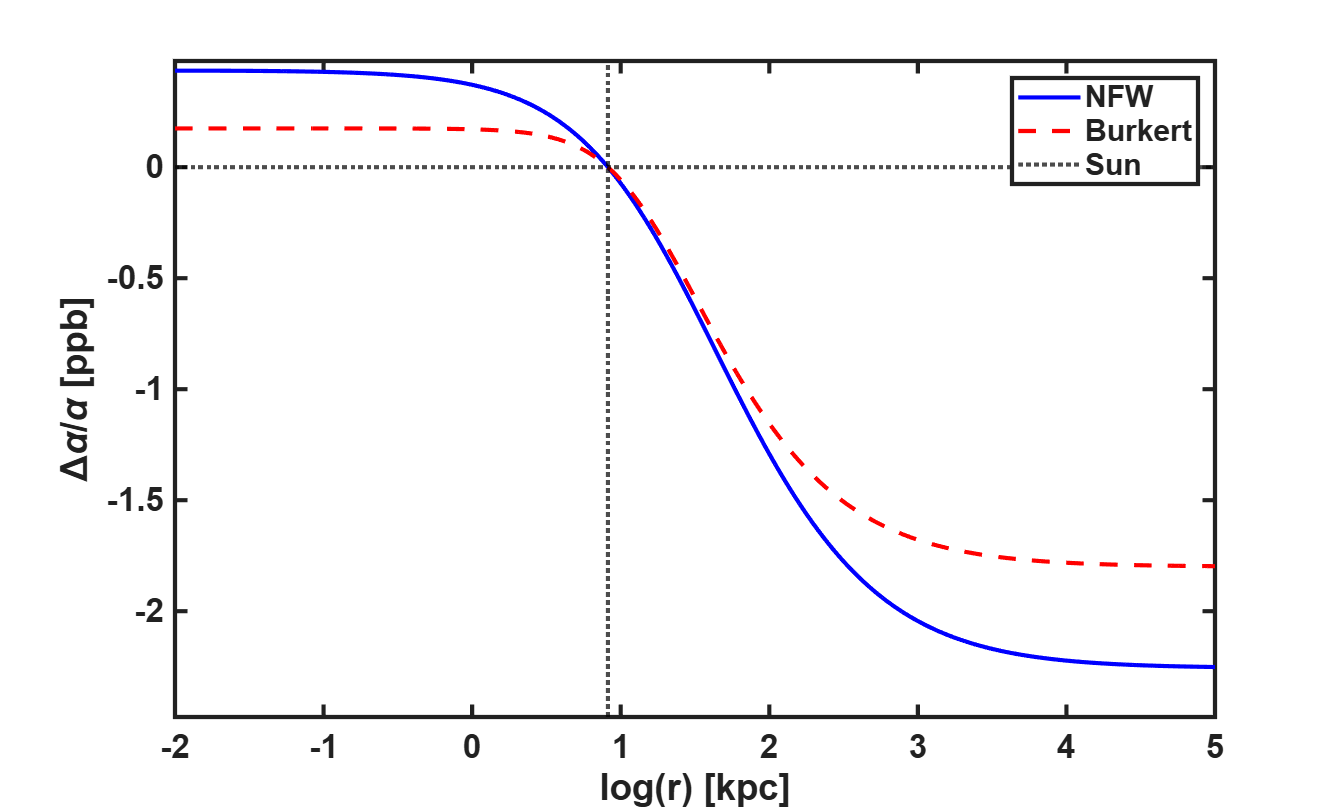}
\includegraphics[width=0.32\textwidth,keepaspectratio]{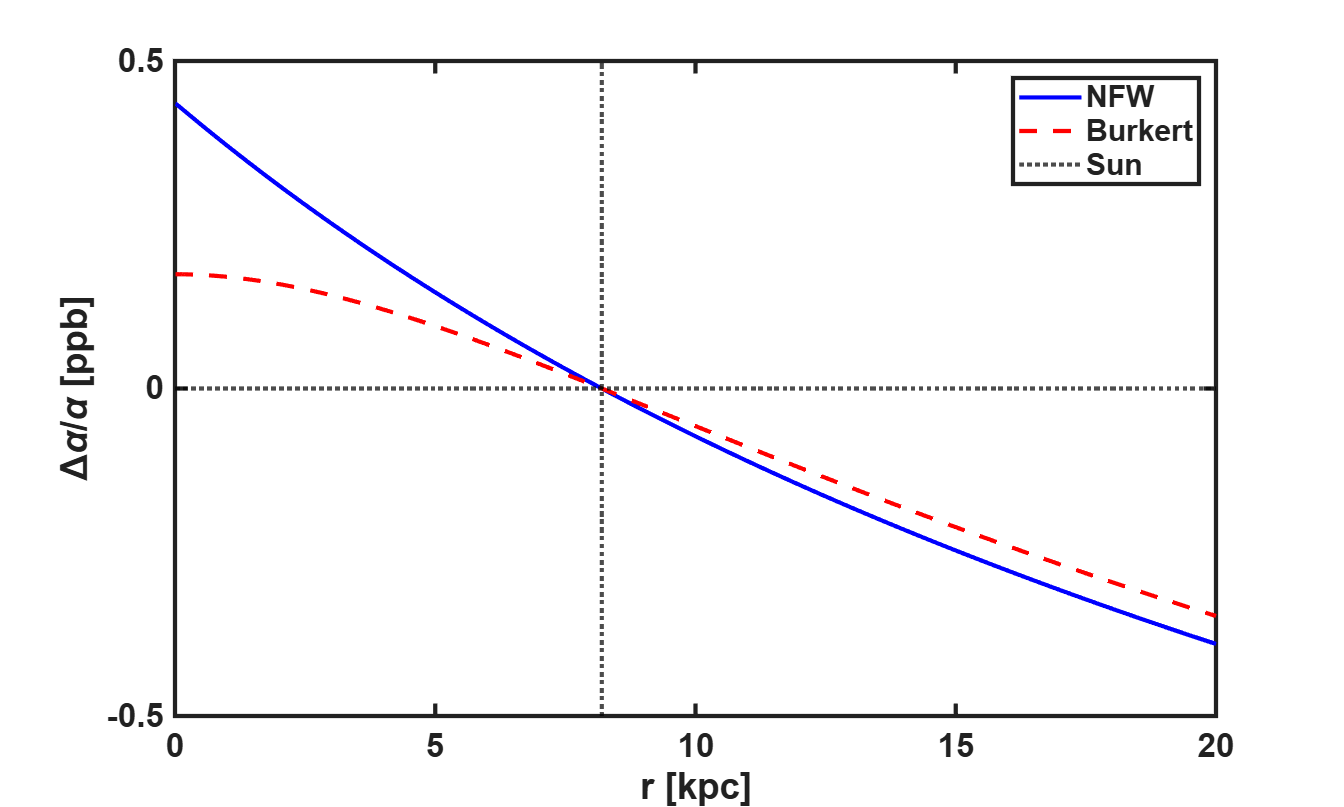}
\caption{Relative variations of $\alpha$ in Davoudiasl \& Giardino models with $g_\mu=-1.0\times10^{-19}$, $g_X=1.0\times10^{-19}$ and $m_X=1 {\rm GeV}$, for two different dark matter density profiles. Top and bottom panels correspond to scalar field masses  $m_\phi=10^{-1}{\rm kpc}^{-1}$ and $m_\phi=10^{-6}{\rm kpc}^{-1}$ respectively. Left and center panels show $\Delta\alpha_\infty/\alpha_\infty$ and $\Delta\alpha/\alpha$ with the Galactocentric distance shown in logarithmic scale, while the right panel shows the behavior of $\Delta\alpha/\alpha$ near the Solar System. The vertical dotted line identifies the position of the Solar System.}
\label{fig01}
\end{figure*}
%%%%%%%%%%%%%%%%%%%%%%%%%%%%%%%%%%%%%%%%%%%%%%%%%%%%%%%%%%%%%%%%%%%%%%%%%%%%%%

Figure \ref{fig01} shows two particular examples, illustrating how, with somewhat optimistic model parameters, one can have parts per billion (ppb) level variations between the two asymptotic regimes. One immediately sees that in this model, given the expected opposite signs of $g_\mu$ and $g_X$, which stems from the sign conventions in \cite{Davoudiasl} and is preserved in the present work, the fine-structure constant will necessarily have a larger value towards the Galactic center (as compared to the local one), and a smaller value away from it---the latter can be thought of as the background cosmological or 'vacuum' value. In passing, we note that for symmetron models \cite{Hinterbichler} one would have an opposite behavior (a consequence, {\it inter alia}, of the fact that in that case the relation between the field and $\alpha$ is quadratic rather than linear), but symmetron models leading to interesting levels of $\alpha$ variations always require fine-tuning of some of the model's parameters.

This example also shows that for identical couplings and masses, the NFW profile always gives larger variations (in absolute value) than the Burkert profile. Last but not least, it is clear that given the local normalization any variations should be small in our neighborhood, growing approximately linearly with distance from the Solar System, and almost identical for the two density profiles. Constraining these models therefore requires measurements of $\alpha$ at a wide range of Galactocentric distances, including those probing the two asymptotic regimes.

%%%%%%%%%%%%%%%%%%%%%%%%%%%%%%%%%%%%%%%%%%%%%%%%%%%%%%%%%%%%%%%%%%%%%%%%%%%%%%%
\section{\label{AlphaRes}Constraints from $\alpha$ data}

A range of astrophysical measurements of $\alpha$ can be used to constrain the model. Most notably, solar twins have recently been used to provide such measurements at various relatively nearby Galactocentric distances, i.e.\ $\lesssim 5$\,pc \cite{MurphyG,Berke}. To probe the asymptotic regimes we rely on the constraint of \cite{Hees} near the Galactic center, and on the quasar absorption line measurement of \cite{MurphyQ}, using the ESPRESSO spectrograph on the European Southern Observatory's (ESO's) Very Large Telescope (VLT), for a large-distance constraint. The latter is assumed to be at a Galactocentric distance of 100 kpc, and we are further assuming that the dark matter profile in its host galaxy is similar to that in ours. (Effectively, we may think of this as a measurement in vacuum, away from the center of any galaxy.) Our choice of $100$ kpc for the galactocentric distance in the host galaxy is representative of such QSO measurements (precise distances being difficult to determine). This choice does not drive our results since, as is clear from Fig. \ref{fig01}, the shape of the profiles for reasonable scalar-field masses the field has already reached its asymptotic vacuum value at relevant distances. Together, we have a dataset with 19 measurements, as shown in Table \ref{tab:alpha_data}. 

We will do a standard maximum likelihood analysis separately for the two dark matter density profiles, and including two free model parameters. For the previously defined parameter $Q$, bearing in mind that the local upper limit is around  $Q\sim10^{-38}\, {\rm GeV}^{-2}$, we assume a top-hat logarithmic prior $log(Q)\in[-39,-34]\, {\rm GeV}^{-2}$, since our initial purpose is to obtain constraints from astrophysical data alone, and compare the constraining power of these data with that of the local data. For the scalar field mass, we also assume a top-hat logarithmic prior $\log(m_\phi)\in[-7,1]\, {\rm kpc}^{-1}$. The lower limit corresponds to a cosmological quintessence-type field, with an interaction range $\lambda\sim 10\, {\rm Gpc}$ (recall that $m_\phi\sim H_0\sim 10^{-33}\, {\rm eV}\sim10^{-7}\, {\rm kpc}^{-1}$), while the upper limit $m_\phi\sim10\, {\rm kpc}^{-1}\sim10^{-25}\, {\rm eV}$ would correspond to an interaction range $\lambda\sim 100\, {\rm pc}$ at the limit of what might conceivably be detectable by astrophysical and cosmological measurements.

%%%%%%%%%%%%%%%%%%%%%%%%%%%%%%%%%%%%%%%%%%%%%%%%%%%%%%%%%%%%%%%%%%%%%%%%%%%%%%
\begin{figure*}
\centering
\includegraphics[width=0.49\textwidth,keepaspectratio]{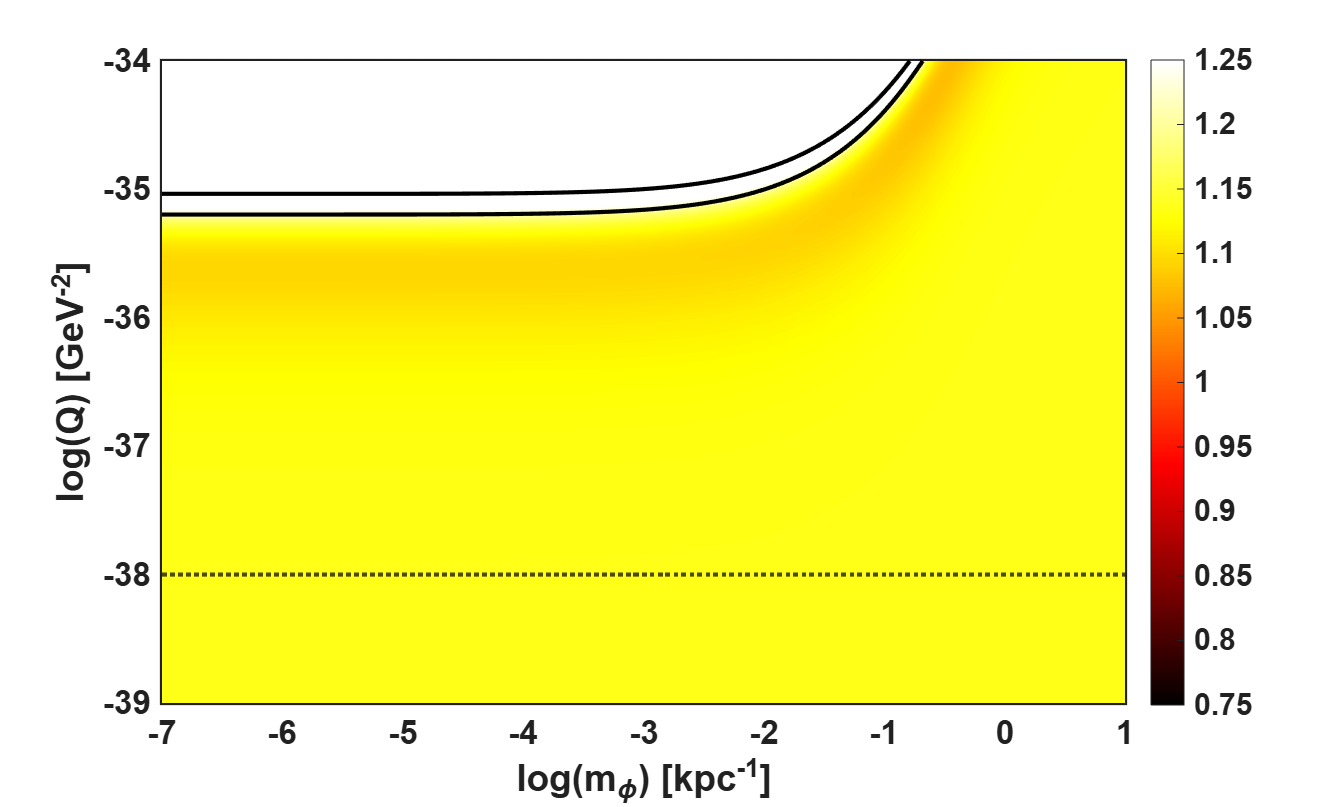}
\includegraphics[width=0.49\textwidth,keepaspectratio]{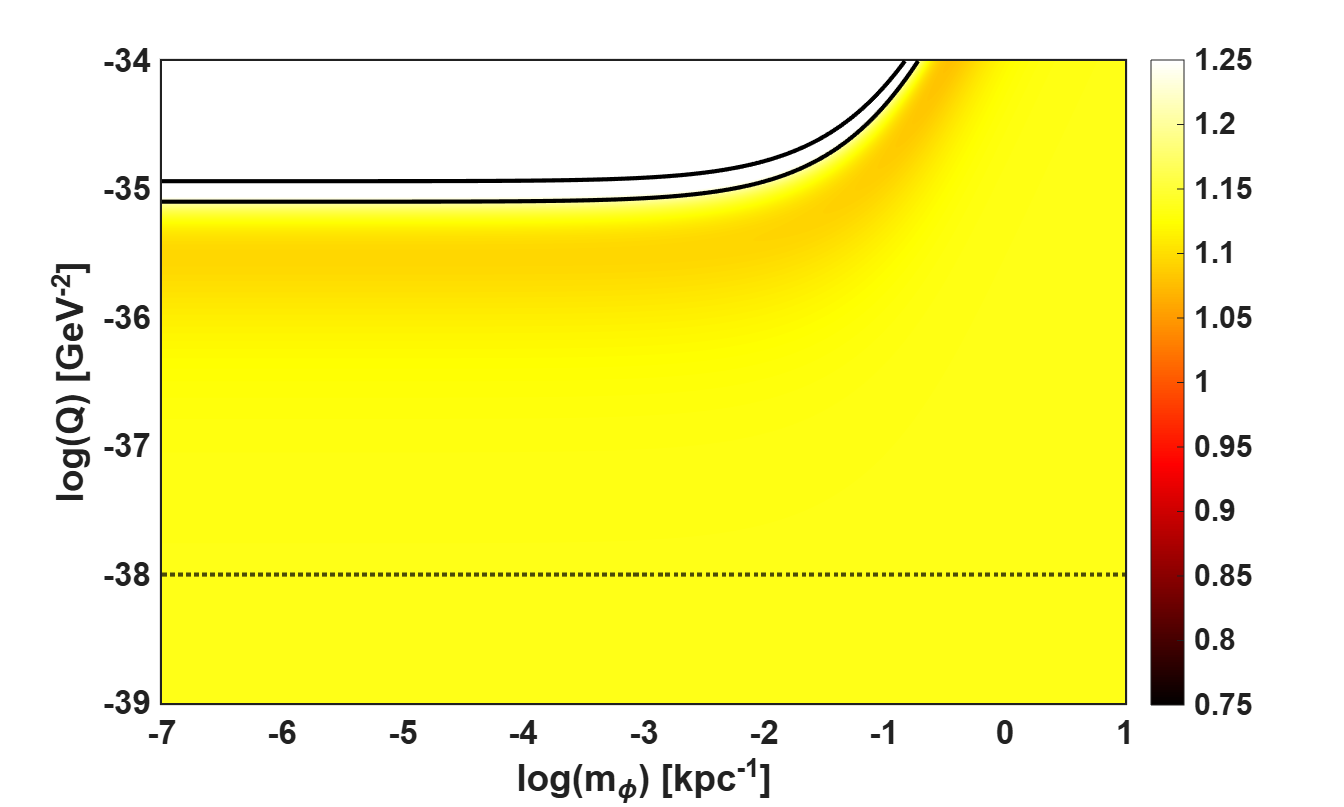}
\includegraphics[width=0.49\textwidth,keepaspectratio]{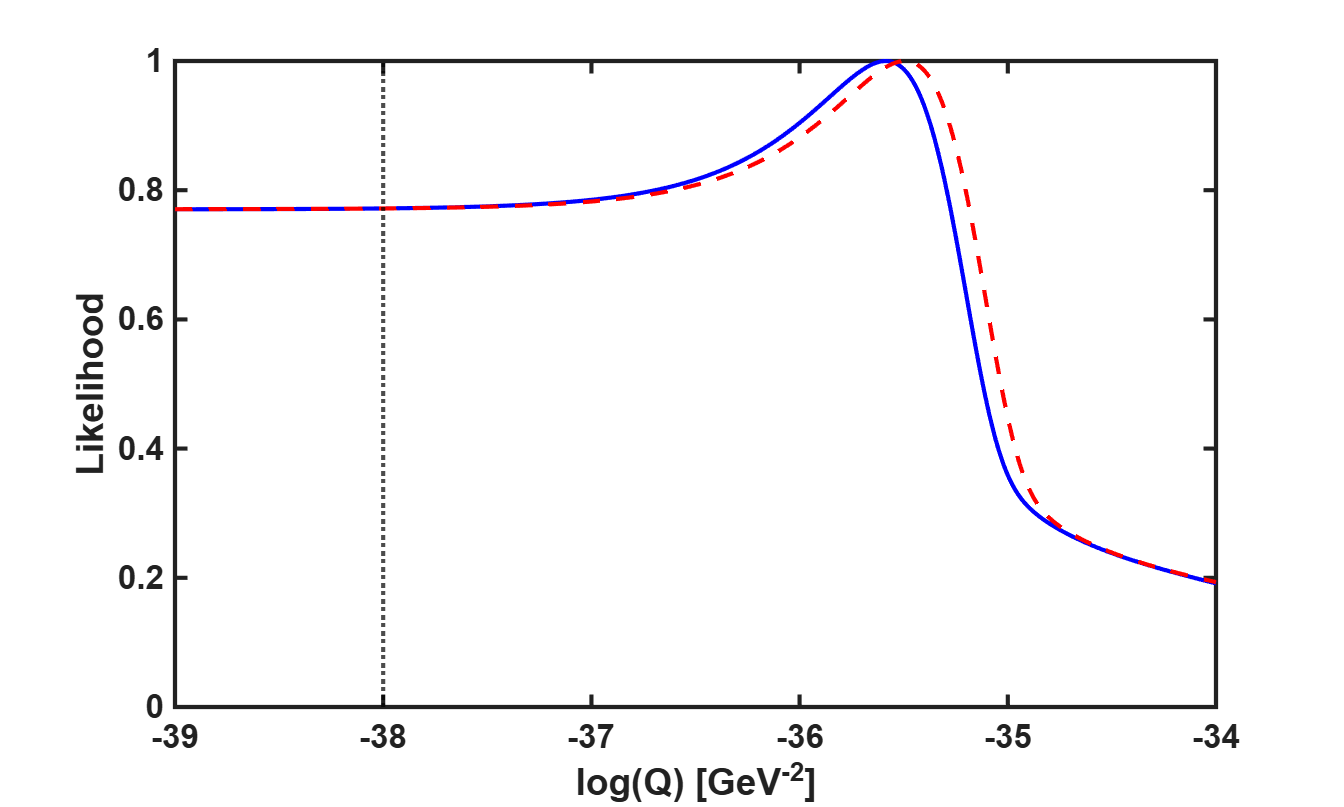}
\includegraphics[width=0.49\textwidth,keepaspectratio]{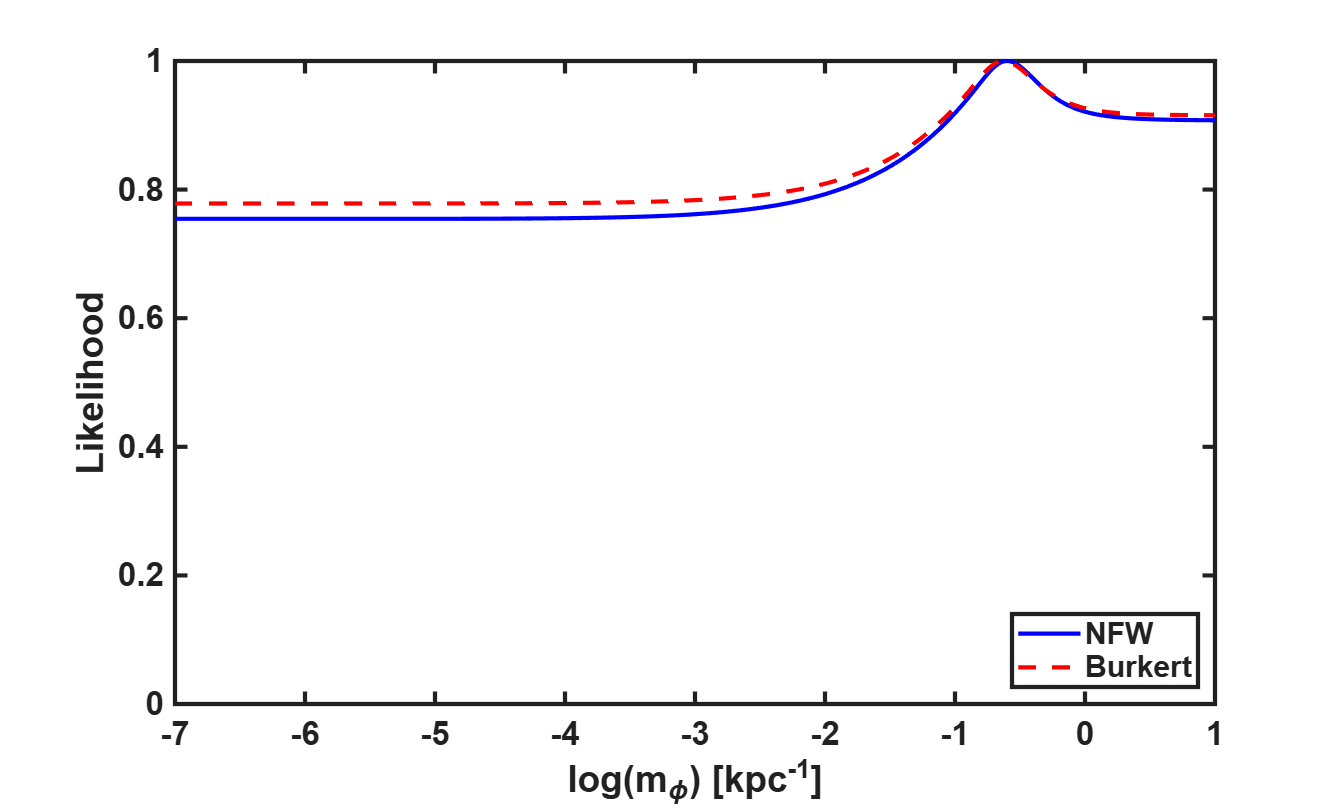}
\caption{Current constraints from $\alpha$ data. The top panels show the 2D parameter space for the NFW and Burkert profiles (left and right panels respectively). The black lines show the $1\sigma$ and $2\sigma$ confidence levels, and the colormap is the reduced $\chi^2$. The bottom panels show the marginalized posterior likelihoods for each parameter, for the two models. The dotted line corresponds to the approximate local experimental limit.}
\label{fig02}
\end{figure*}
%%%%%%%%%%%%%%%%%%%%%%%%%%%%%%%%%%%%%%%%%%%%%%%%%%%%%%%%%%%%%%%%%%%%%%%%%%%%%%

Figure \ref{fig02} shows the results of this analysis. Overall, the constraints from current astrophysical measurements of $\alpha$ are weaker than the local ones, by approximately three orders of magnitude in the case of $Q$. Specifically, we find the following $\Delta\chi^2=1$ upper limits
\begin{subequations}
\bq
\log(Q)_{N}&<&-35.2\\
\log(Q)_{B}&<&-35.1\,,
\eq
\end{subequations}
though this will depend on the chosen prior, especially on its upper limit. We note that here and in what follows the posterior likelihoods are manifestly non-Gaussian, so the reported $\Delta\chi^2=1$ limits do not necessarily correspond to the usual $68.3\%$ confidence levels. Additionally, we note that the aggressive choice $\Delta\chi^2=1$ is also a pragmatic one: for more conservative ones, e.g. $\Delta\chi^2=4$, there would more often be no constraints.

On the other hand, the scalar field mass is not constrained at all if it is at the upper end of our assumed range, for the reason we have outlined above: these large masses correspond to small-scale interactions, and constraining them would require a spatially dense dataset which samples such small scales. Conversely, small masses correspond to large scale (effectively cosmological) interactions, and these are indeed constrained by the existing quasar absorption line measurements. We also confirm that the constraints are qualitatively similar for the two profiles, the only discernible difference being a modest overall shift in the value for the limit on $Q$.

%%%%%%%%%%%%%%%%%%%%%%%%%%%%%%%%%%%%%%%%%%%%%%%%%%%%%%%%%%%%%%%%%%%%%%%%%%%%%%%
\section{\label{MuRes}Joint constraints from $\alpha$ and $\mu$ data}

While there is currently no robust observational evidence for variations of $\alpha$ in the Galaxy, there have been recent suggestions of such variations of the proton-to-electron mass ratio, $\mu$. These have been reported in \cite{Vorotyntseva1, Vorotyntseva2,Vorotyntseva3}, to which we refer the reader for analysis details, but for convenience they are summarized in Table \ref{table1}. As a word of caution, we note that all six measurements are from archival data, from the Herschel Space Observatory and the IRAM 30-meter telescope, and are therefore potentially vulnerable to systematics. Moreover, a more recent work by the same authors \cite{Vorotyntseva4}, slightly improves the results in \cite{Vorotyntseva1} but also shows that these results have a considerable dependence on whether the laboratory wavelengths for the transitions relevant to the analysis are taken from theoretical calculations or measured in laboratory experiments. Mindful of these caveats, we take the earlier of the two results, and more broadly take these claims of variations at face value, and explore their potential implications for the models under consideration.

In many extensions of the Standard Model where $\alpha$ has time, space or environmental variations, the same is also expected to occur for other parameters, including $\mu$. In our present case, the scalar field responsible for the long-range force could also couple to electrons and/or protons \cite{ROPP,Uzan}. Given the exploratory nature of the analysis in this section we will not make further model-dependent assumptions in this regard, but will instead take a general---and purely phenomenological---assumption that
\be
\frac{\Delta\mu}{\mu}=P\frac{\Delta\alpha}{\alpha}\,,
\ee
where $P$ is a constant. In fact such a relation does exist in many classes of models with varying constants, including Grand Unified Theories (GUTs) \cite{Coc}, dilaton-type models \cite{Nakashima} and more phenomenological UV cutoff models \cite{Lee}. In principle $P$ can have either sign (or vanish), and need not be of order unity: it can be significantly larger or (somewhat less likely) smaller. For example, the models considered in the three works cited in this paragraph have approximate values of $P=-19.5$, $P=+87.2$ and $P=-153$ respectively. Evidently, considering our earlier discussion and assuming that the $\mu$ data is correct, in the Davoudiasl \& Giardino context we must have $P>0$, since the model predicts a positive relative variation of $\alpha$ at small galactocentric distances, and the $\mu$ data suggests a variation with the same sign at those distances. (By contrast, in a symmetron-type model one would need $P<0$.) This is a potentially straightforward way to distinguish between the two model classes. In what follows we will assume a logarithmic prior range $log(P)\in[-1,3]$, which comfortably spans the full range of values of $P$ known to occur in specific realizations of the GUT paradigm.

\begin{figure*}
\centering
\includegraphics[width=0.32\textwidth,keepaspectratio]{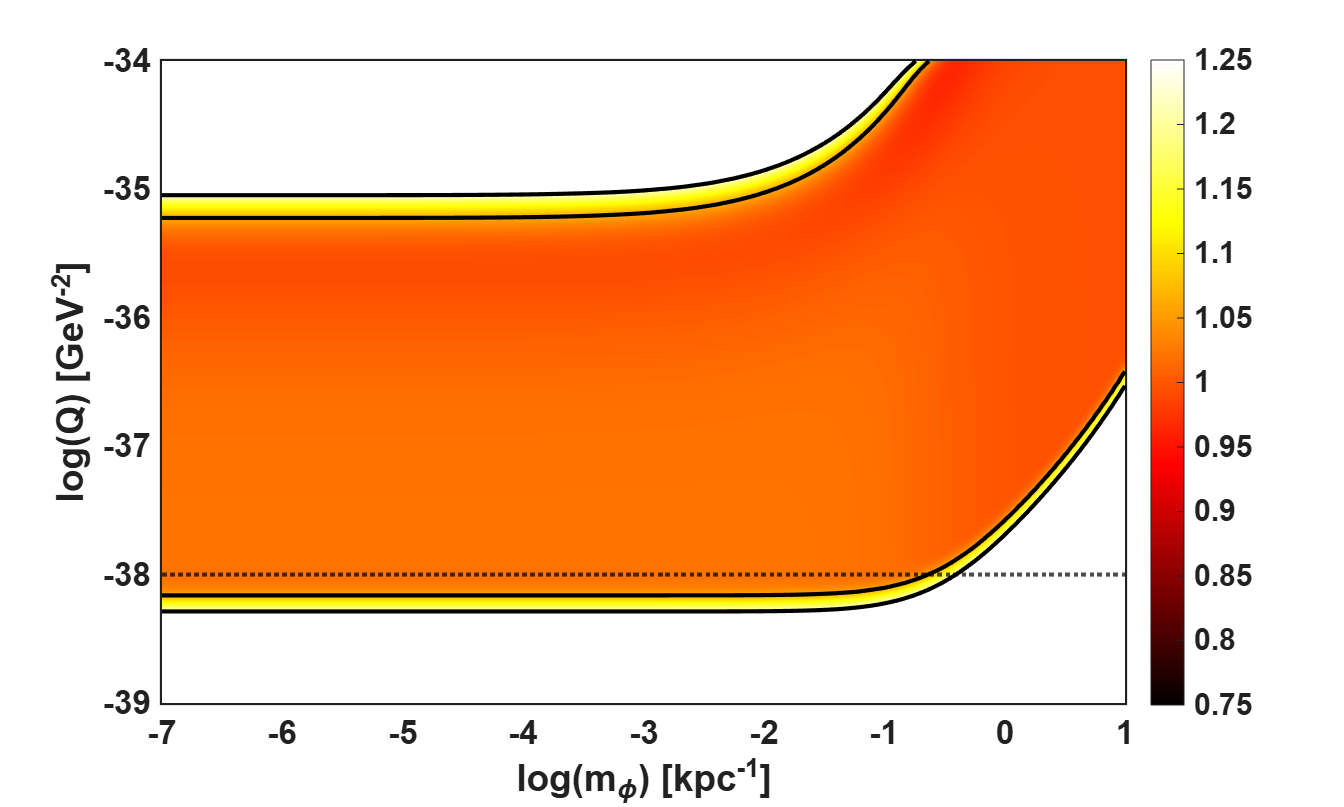}
\includegraphics[width=0.32\textwidth,keepaspectratio]{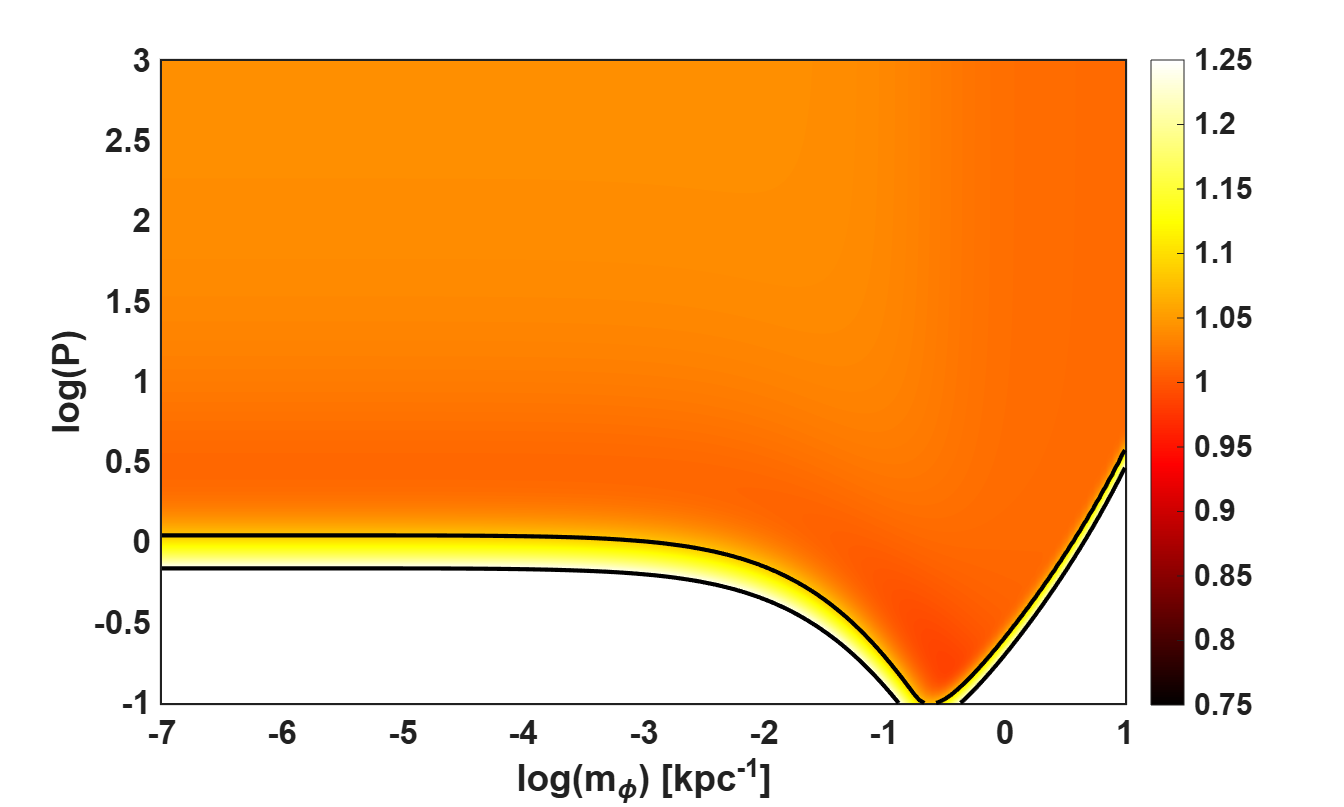}
\includegraphics[width=0.32\textwidth,keepaspectratio]{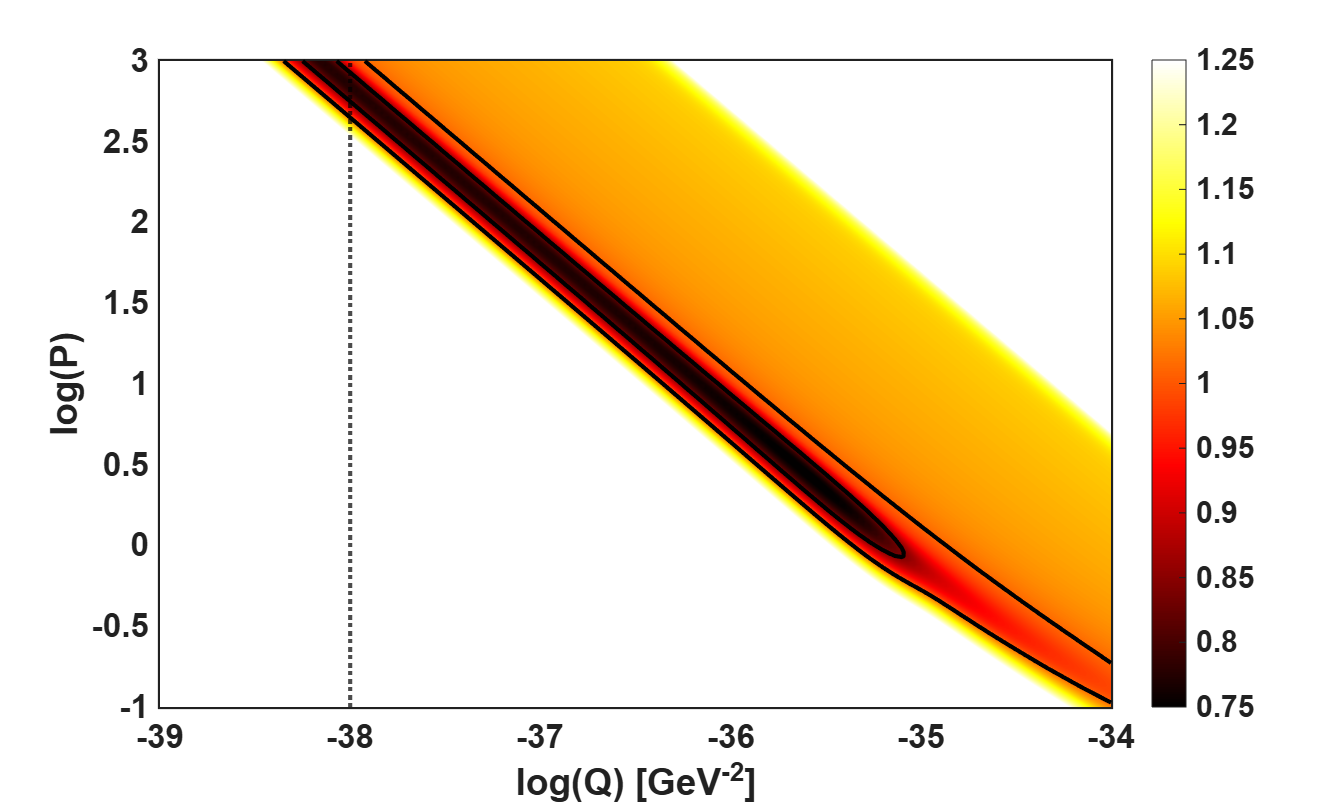}
\includegraphics[width=0.32\textwidth,keepaspectratio]{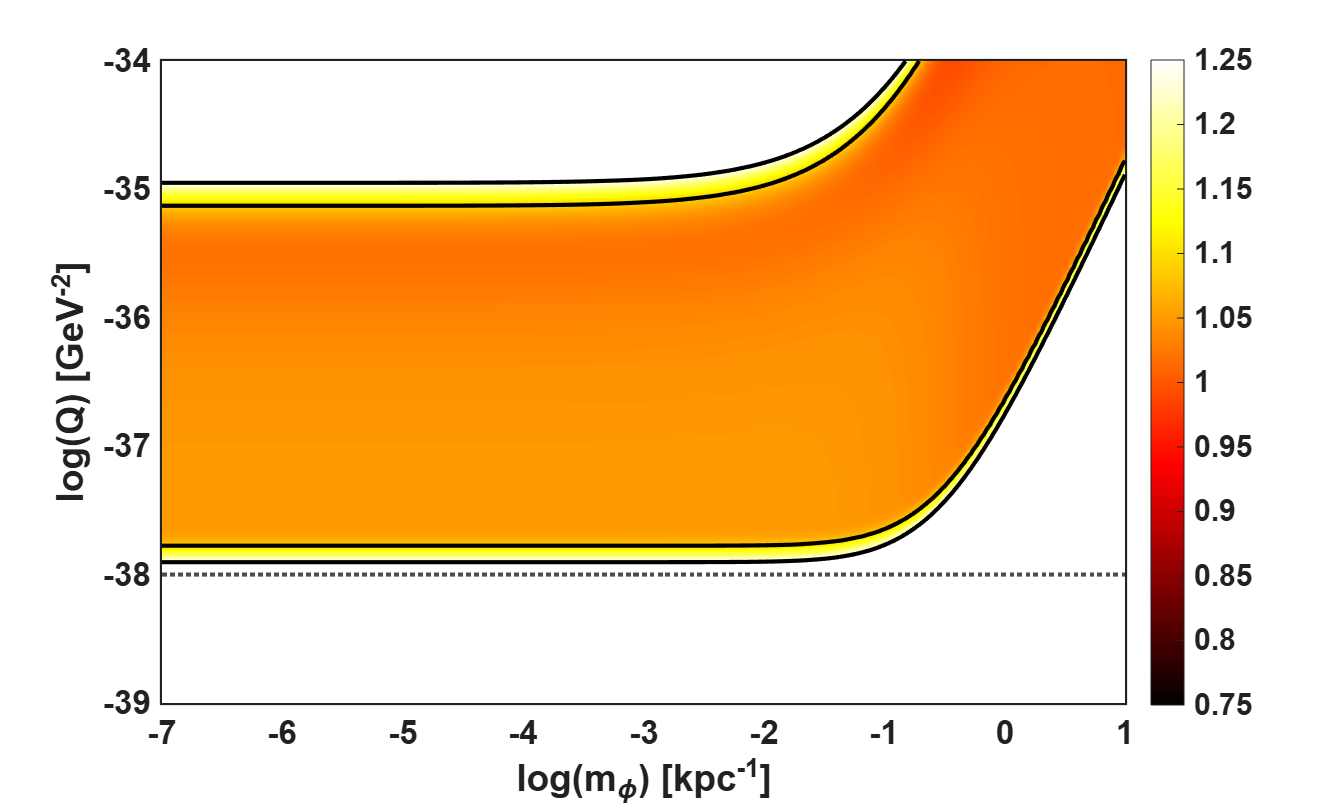}
\includegraphics[width=0.32\textwidth,keepaspectratio]{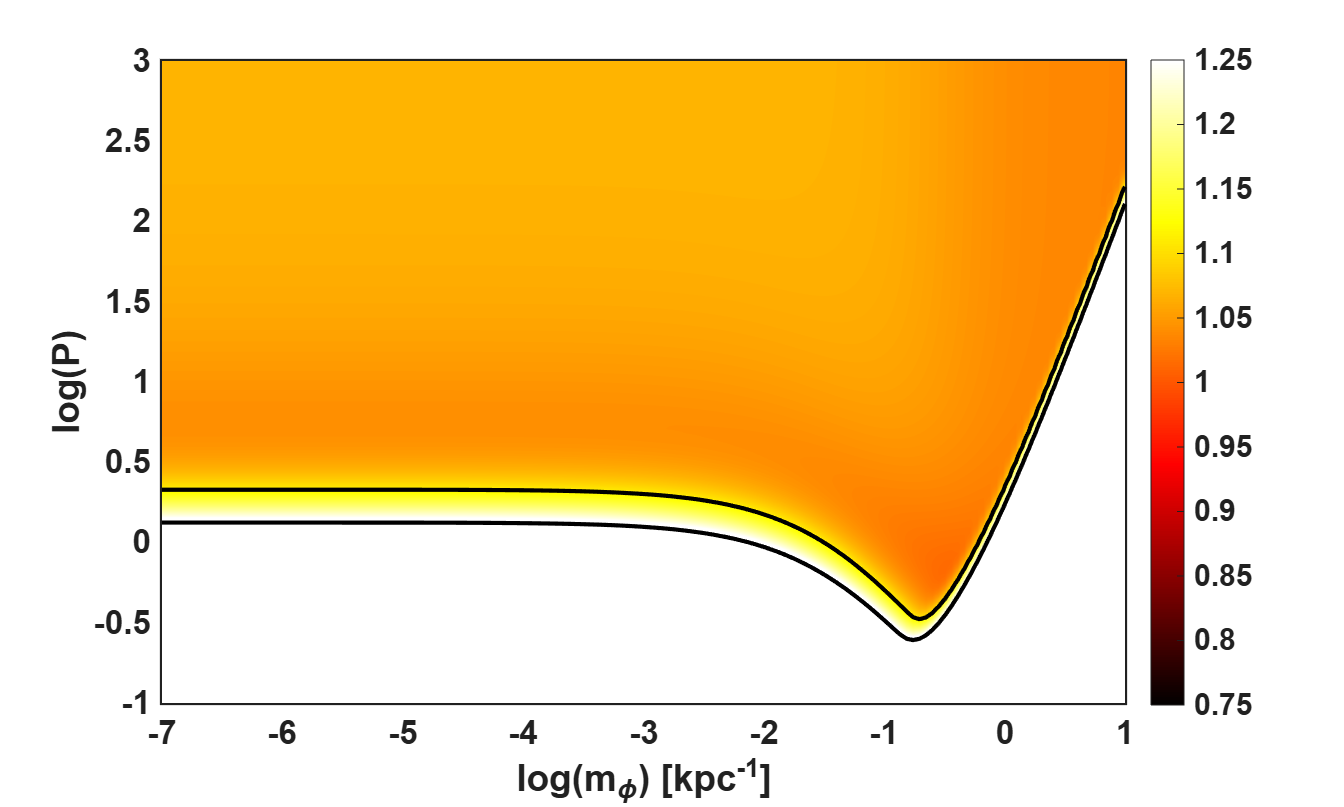}
\includegraphics[width=0.32\textwidth,keepaspectratio]{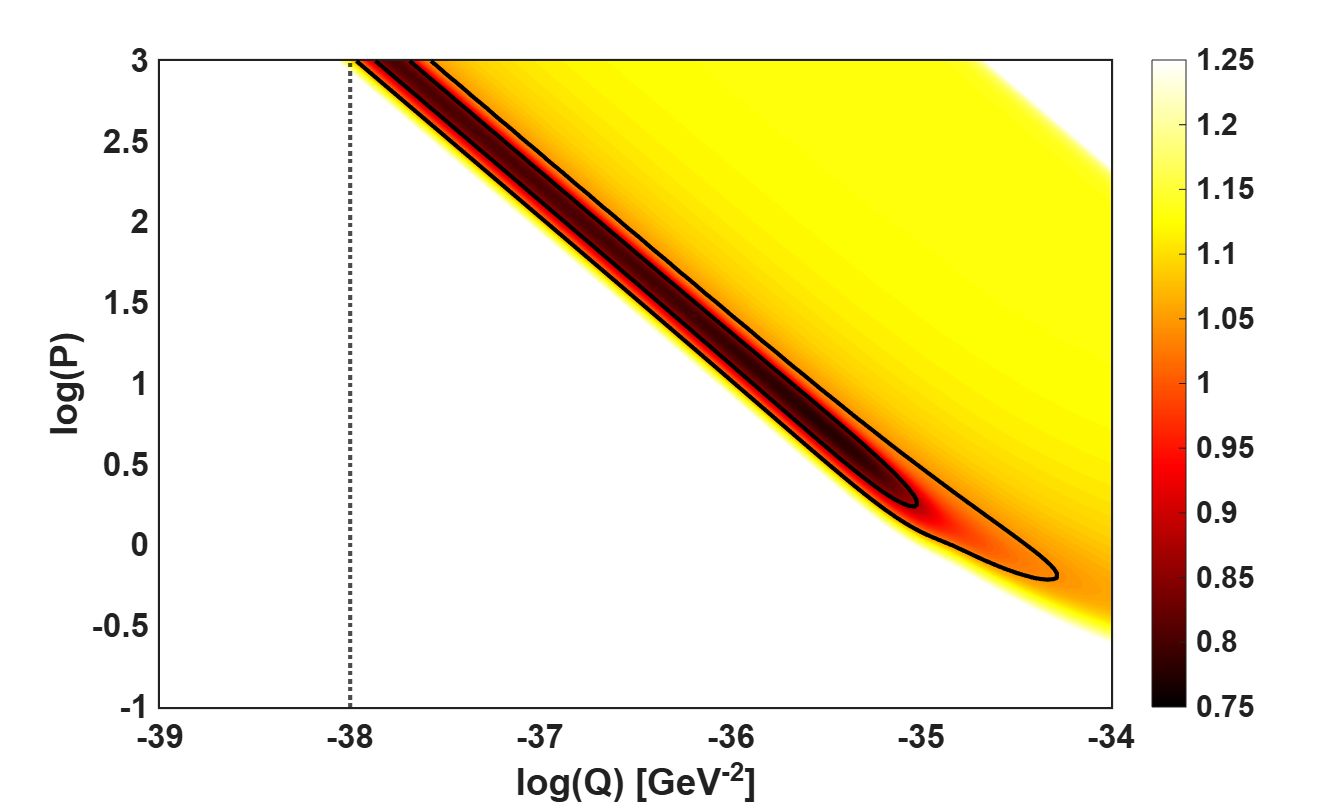}
\includegraphics[width=0.32\textwidth,keepaspectratio]{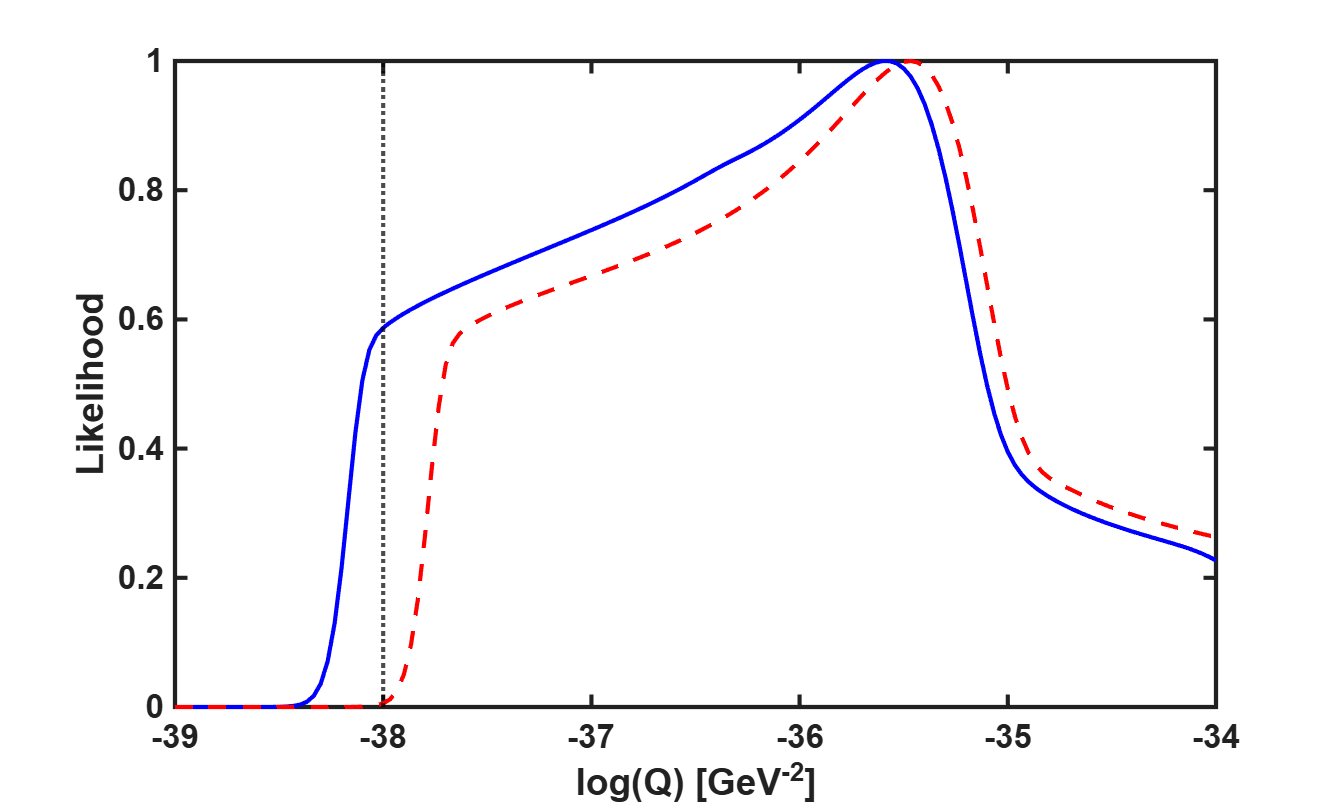}
\includegraphics[width=0.32\textwidth,keepaspectratio]{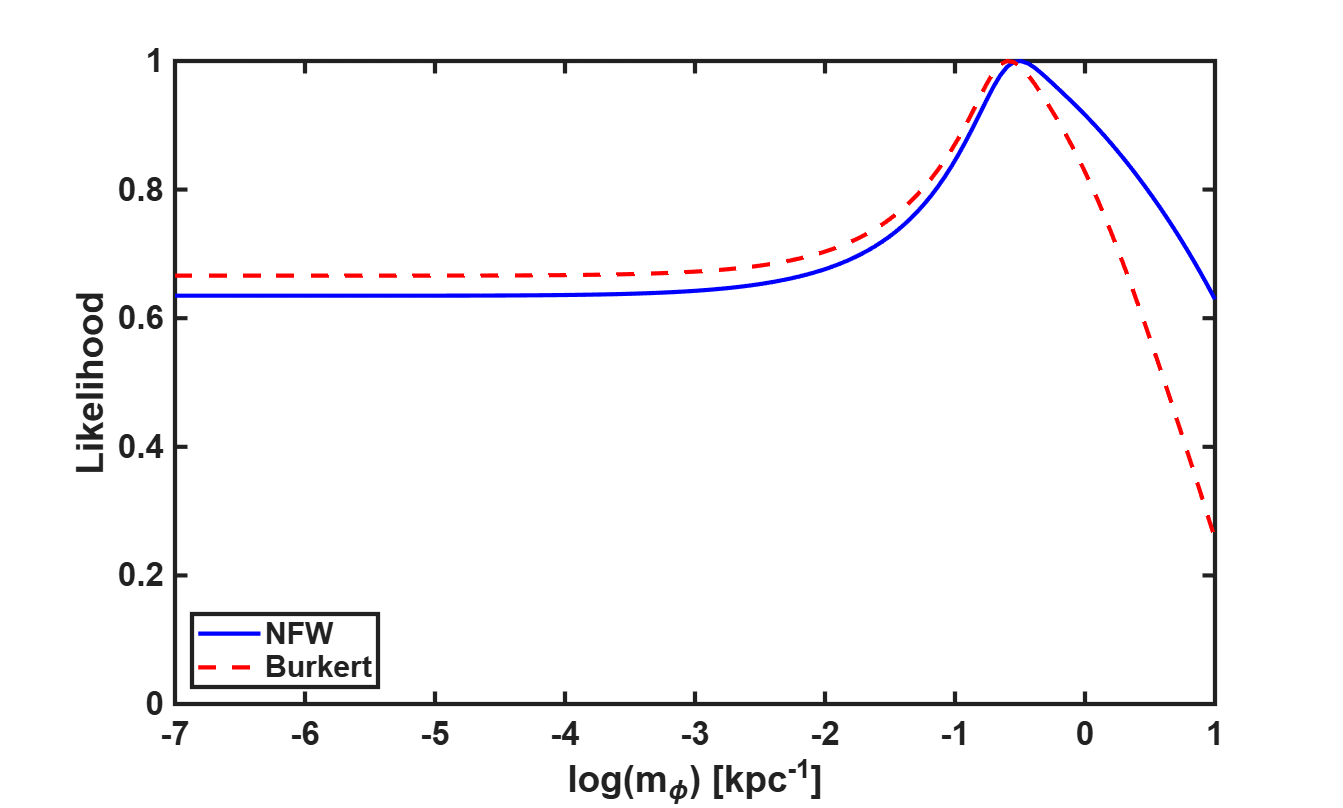}
\includegraphics[width=0.32\textwidth,keepaspectratio]{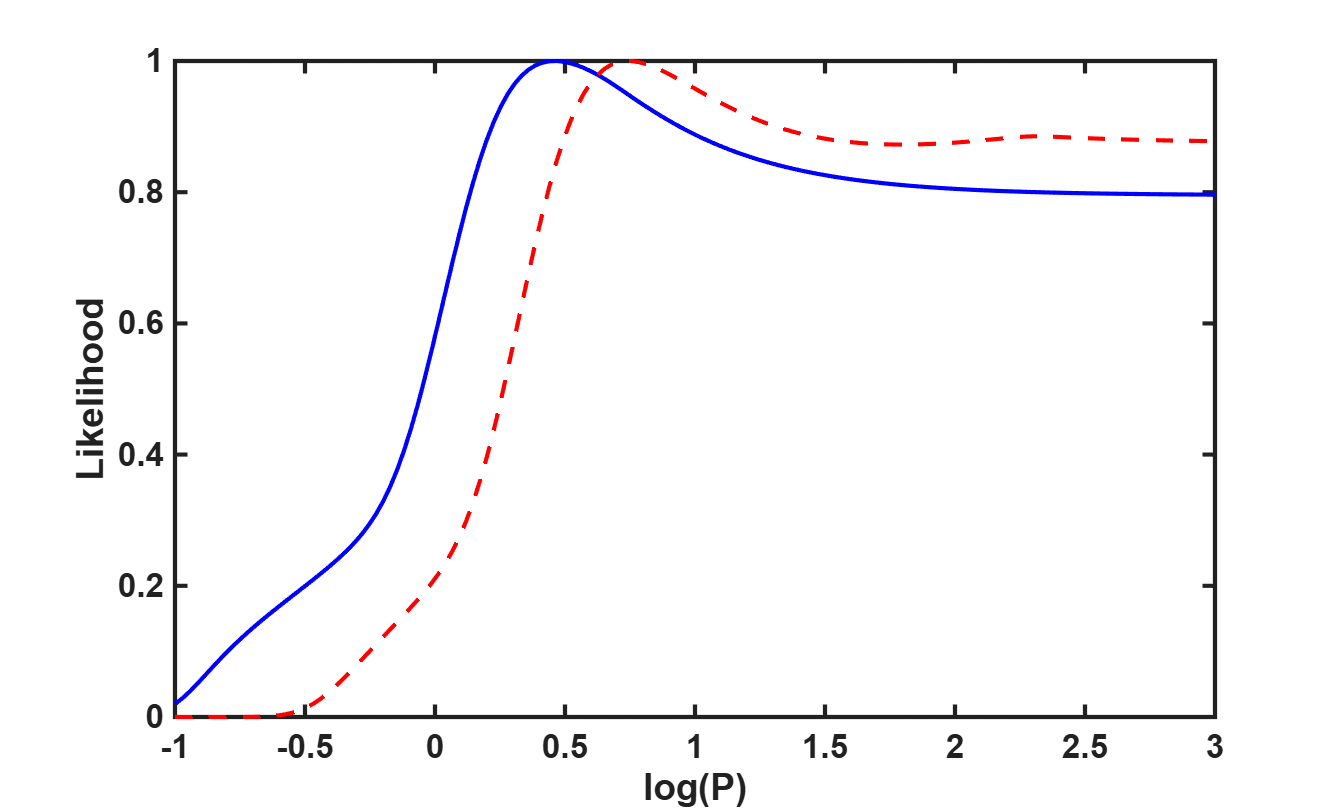}
\caption{Current joint constraints from $\alpha$ and $\mu$ data. The top and middle panels show the three 2D parameter spaces, with the third parameter marginalized for the NFW and Burkert profiles respectively. The black lines show the $1\sigma$ and $2\sigma$ confidence limits, and the colormap is the reduced $\chi^2$. The bottom panels show the marginalized posterior likelihoods for each parameter and dark matter profile. The dotted line corresponds to the approximate local experimental limit.}
\label{fig03}
\end{figure*}

With these assumptions, we can extend the analysis of the previous section, including $P$ as a third free parameter. The results of this analysis, using the same broad agnostic prior on $Q$ as in the previous section, are shown in Figure \ref{fig03}. Specifically, we find the following best-fit values and $\Delta\chi^2=1$ ranges for the two dark matter profiles
\begin{subequations}
\bq
\log(Q)_{N}&=&-35.6^{+0.4}_{-2.3}\\
\log(Q)_{B}&=&-35.5^{+0.4}_{-2.0}\,.
\eq
\end{subequations}
There is no statistically significant preference for a specific interaction range, while a value of $P$ larger than unity is clearly preferred: the $\Delta\chi^2=1$ lower limits are 
\begin{subequations}
\bq
\log(P)_{N}&>&0.01\\
\log(P)_{B}&>&0.32\,.
\eq
\end{subequations}
Last but not least, $P$ and $Q$ are anticorrelated as expected.

For the NFW profile the astrophysical results are marginally consistent with the local bound: ${\rm log} \, Q = -38$ lies just outside the 1D $\Delta \chi^2 = 1$ limit, but within the 1$\sigma$ contour of the 2D (${\rm log} \, (Q)$, $m_\phi$) confidence region, However, this requires values of $P$ at the upper edge of our prior (${\rm log} \, (P) \le 3$). For the Burkert profile, by contrast, the local bound lies outside even the 2$\sigma$ contour of the same 2D region.

Physically, the main reason is that, since for the same parameters the Burkert profile leads to smaller variations than the NFW one, it requires a larger value of the couplings (and, therefore, of $Q$) to account for the $\mu$ variations. Naturally, these results assume that the $\mu$ measurements are correct.

\begin{figure*}
\centering
\includegraphics[width=0.32\textwidth,keepaspectratio]{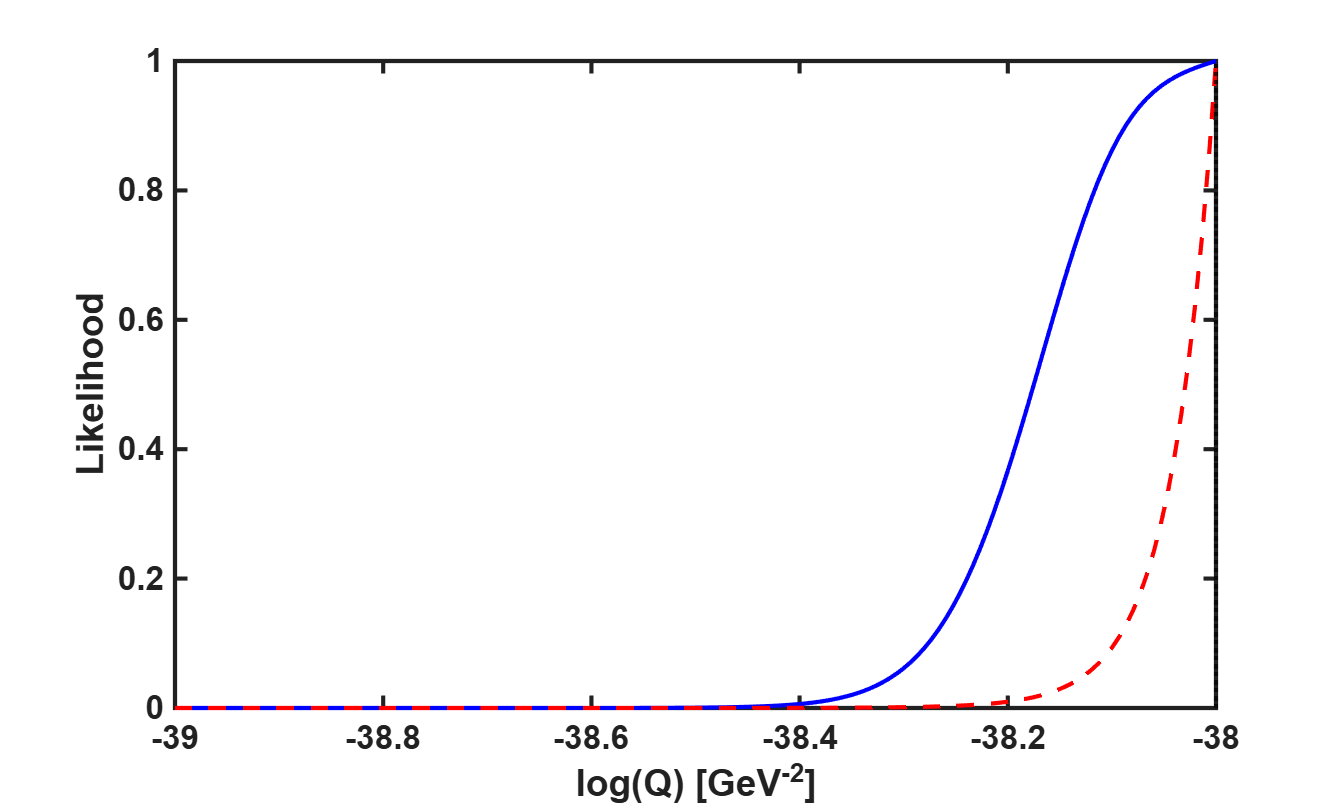}
\includegraphics[width=0.32\textwidth,keepaspectratio]{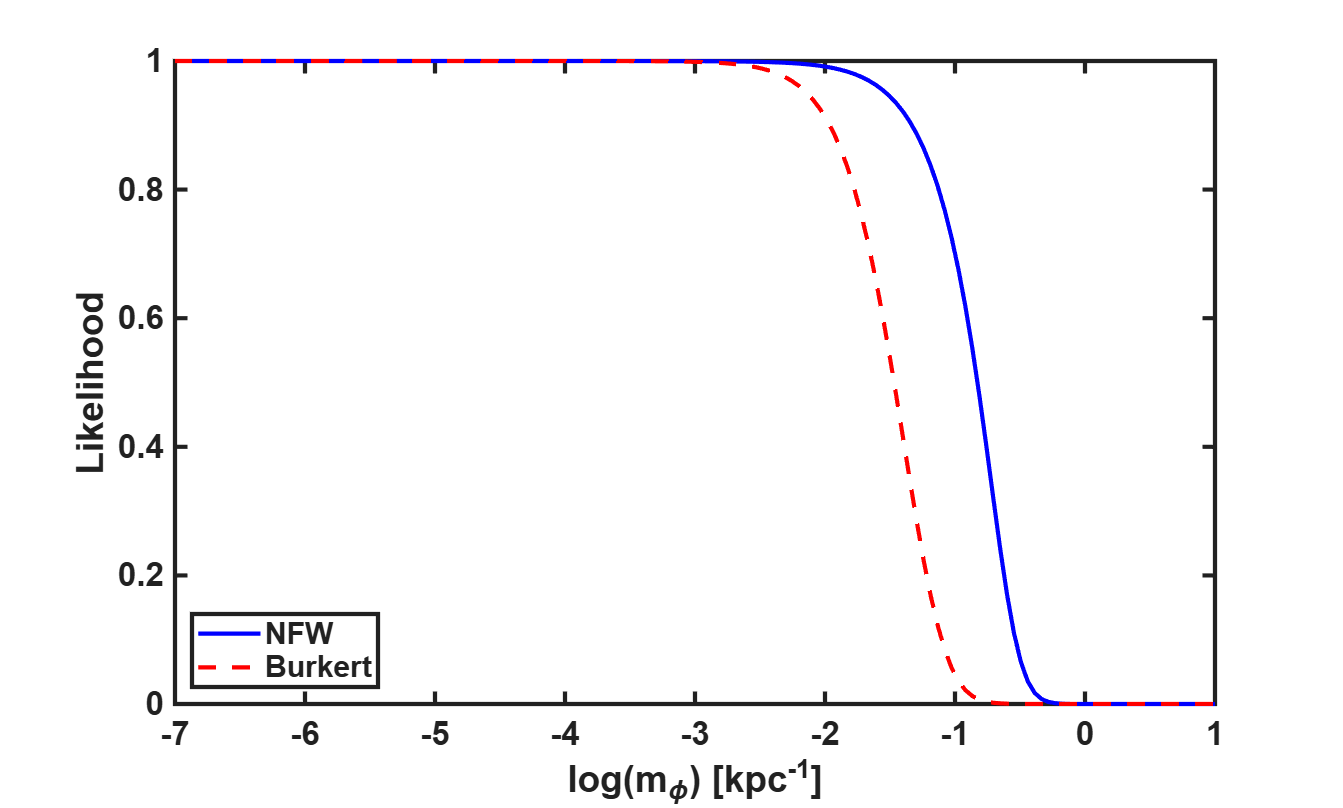}
\includegraphics[width=0.32\textwidth,keepaspectratio]{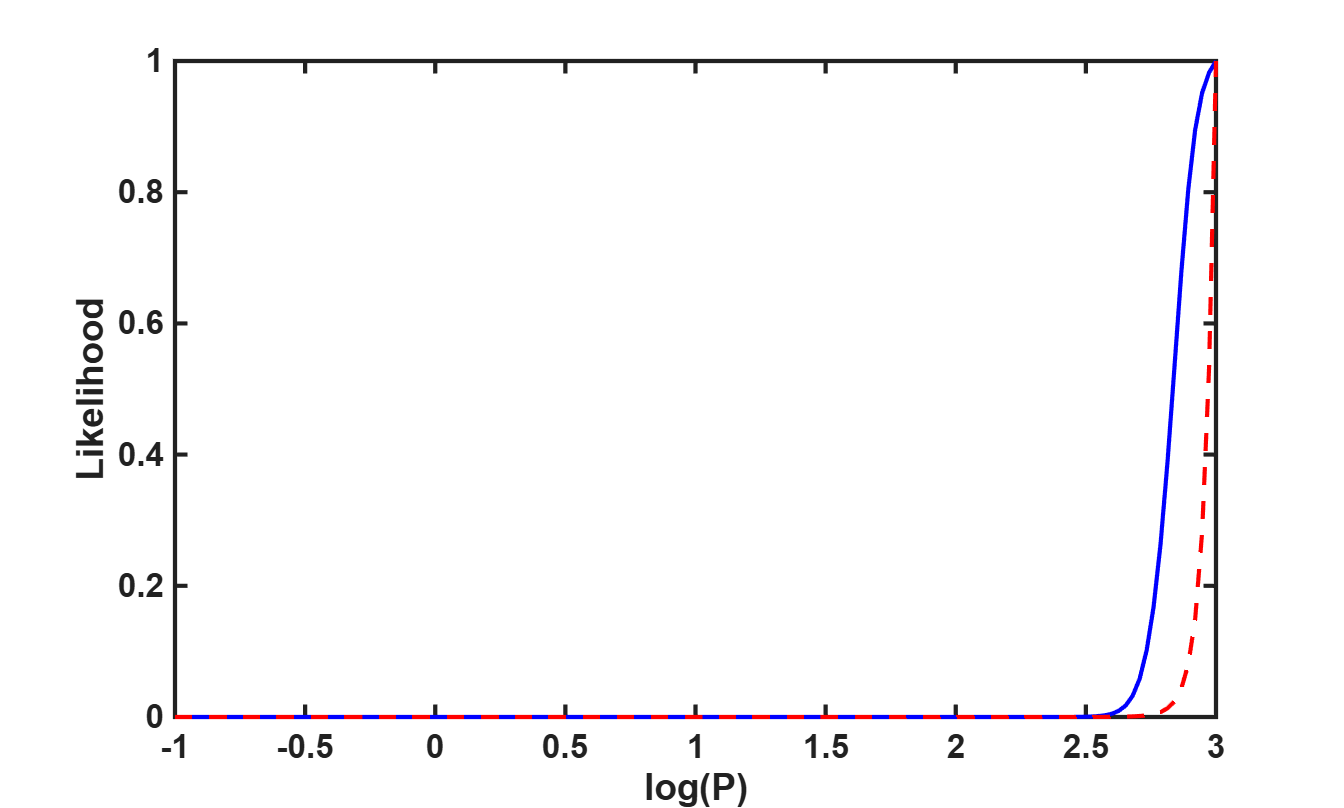}
\caption{Same as the bottom row of Fig. \ref{fig03}, but with narrower priors on $Q$, informed by the local experimental constraints.}
\label{fig04}
\end{figure*}

This can be confirmed if one strictly enforces the local constraint $Q<10^{-38}\, \rm{GeV}^{-2}$ and assumes a top-hat logarithmic prior ${\rm log}(Q)\in[-39,-38]\, {\rm GeV}^{-2}$, in which case one obtains the marginalized posterior likelihood results shown in Fig. \ref{fig04}. We now have lower limits for both $Q$ and $P$,
\begin{subequations}
\bq
\log(Q)_{N}&>&-38.2\\
\log(Q)_{B}&>&-38.0\,,
\eq
\end{subequations}
and
\begin{subequations}
\bq
\log(P)_{N}&>&2.86\\
\log(P)_{B}&>&2.99\,,
\eq
\end{subequations}
but now we also have an upper limit on the scalar field mass,
\begin{subequations}
\bq
\log(m_\phi)_{N}&<&-0.91\\
\log(m_\phi)_{B}&<&-1.56\,.
\eq
\end{subequations}
moreover, the best-fit parameter set in the full 3D space has a reduced chi-square of
\begin{subequations}
\bq
\chi^2_{\nu,N}&=&1.23\\
\chi^2_{\nu,B}&=&1.58\,.
\eq
\end{subequations}
Both values are statistically acceptable for 22 degrees of freedom, lying within the expected $1\sigma$ (NFW) and $2\sigma$ (Burkert) ranges for this statistic.

One interesting outcome of this analysis is the preference for a value of $P$ at the upper limit of our assumed prior range. Relaxing this prior would therefore have an impact on the derived constraints, but we note that we are not aware of any natural GUT model that would lead to such higher values of $P$. These results highlight possible consistency tests, relying on combining local experiments and astrophysical measurements of $\alpha$, which can support or rule out the claimed $\mu$ variation detections---or, conversely, distinguish between dark matter distributions.

%%%%%%%%%%%%%%%%%%%%%%%%%%%%%%%%%%%%%%%%%%%%%%%%%%%%%%%%%%%%%%%%%%%%%%%%%%%%%%
%%%%%%%%%%%%%%%%%%%%%%%%%%%%%%%%%%%%%%%%%%%%%%%%%%%%%%%%%%%%%%%%%%%%%%%%%%%%%%

%%%%%%%%%%%%%%%%%%%%%%%%%%%%%%%%%%%%%%%%%%%%%%%%%%%%%%%%%%%%%%%%%%%%%%%%%%%%%%
%%%%%%%%%%%%%%%%%%%%%%%%%%%%%%%%%%%%%%%%%%%%%%%%%%%%%%%%%%%%%%%%%%%%%%%%%%%%%%

%%%%%%%%%%%%%%%%%%%%%%%%%%%%%%%%%%%%%%%%%%%%%%%%%%%%%%%%%
\section{\label{future}A simple forecast}

We now consider how current constraints can be improved by one additional stellar measurement at Galactocentric distance of 2 or 12\,kpc (i.e.\ 6.2\,kpc closer in to, or 3.8 \,kpc further out from, the Galactic Centre than the Solar System), and also by a combination of these two measurements. Such measurements could plausibly be obtained in a similar approach to the solar twin measurements, using existing 8-to-10-meter optical telescopes (e.g.\ VLT) or perhaps other, more luminous classes of stars such as giants. The increased distance, compared to the existing solar twin measurements at $\lesssim$50\,pc, would imply that a larger uncertainty of $\sim$0.1\,ppm in $\Delta\alpha/\alpha$ should be expected from a sample of distant stars observed for $\sim$100\,h (a not-uncommon allocation of time on such facilities). We therefore adopt an uncertainty of 0.1\,ppm for measurements at 2 and 12\,kpc for the purpose of making some simple forecasts.

In all cases we assume the null case of no variations, and we separately consider two choices of logarithmic prior for $Q$: $\log(Q)\in[-39,-34]\, {\rm GeV}^{-2}$ and $\log(Q)\in[-39,-38]\, {\rm GeV}^{-2}$, which we refer to as wide and narrow priors respectively. For simplicity we only report results for the NFW profile. As the previous sections show, the ones for the Burkert profile will be qualitatively similar.

%%%%%%%%%%%%%%%%%%%%%%%%%%%%%%%%%%%%%%%%%%%%%%%%%%%%%%%%%%%%%%%%%%%%%%%%%%%%%%
\begin{figure*}
\centering
\includegraphics[width=0.49\textwidth,keepaspectratio]{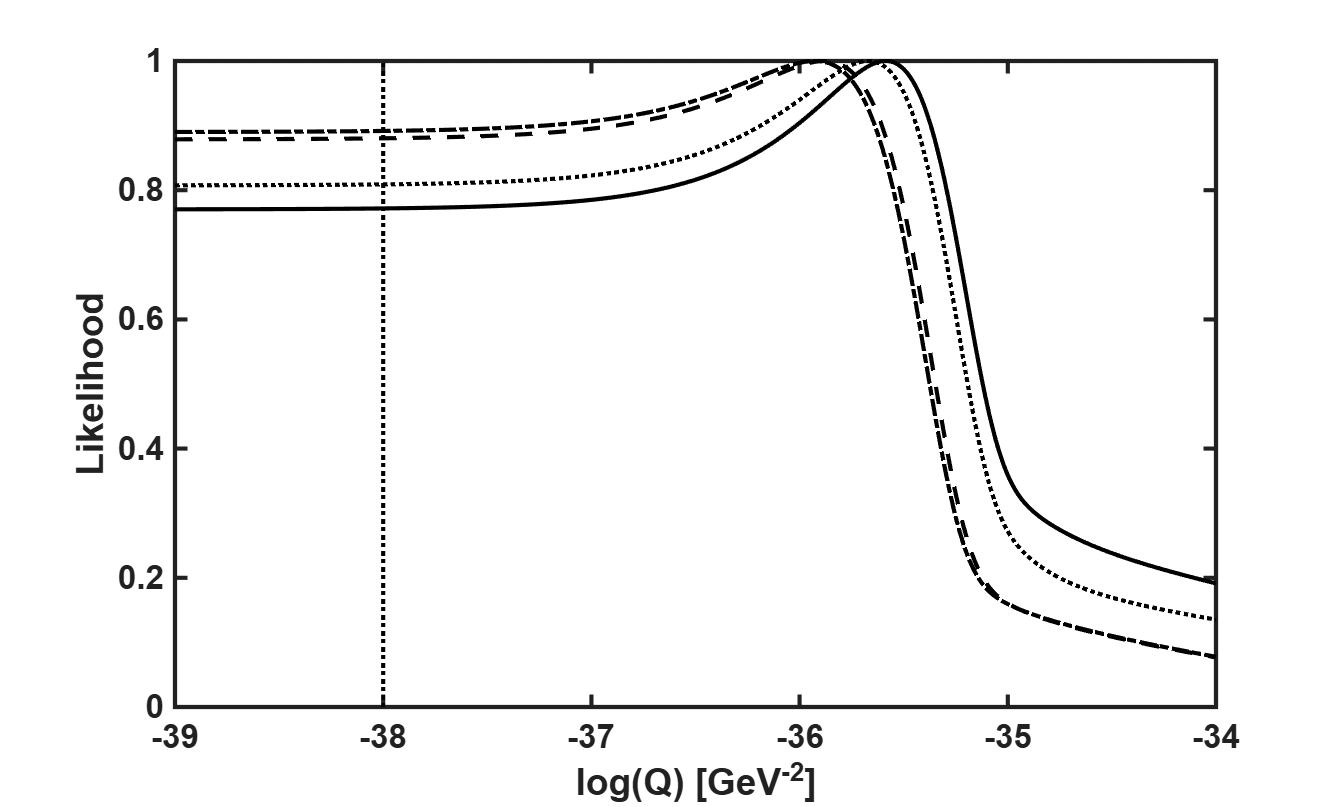}
\includegraphics[width=0.49\textwidth,keepaspectratio]{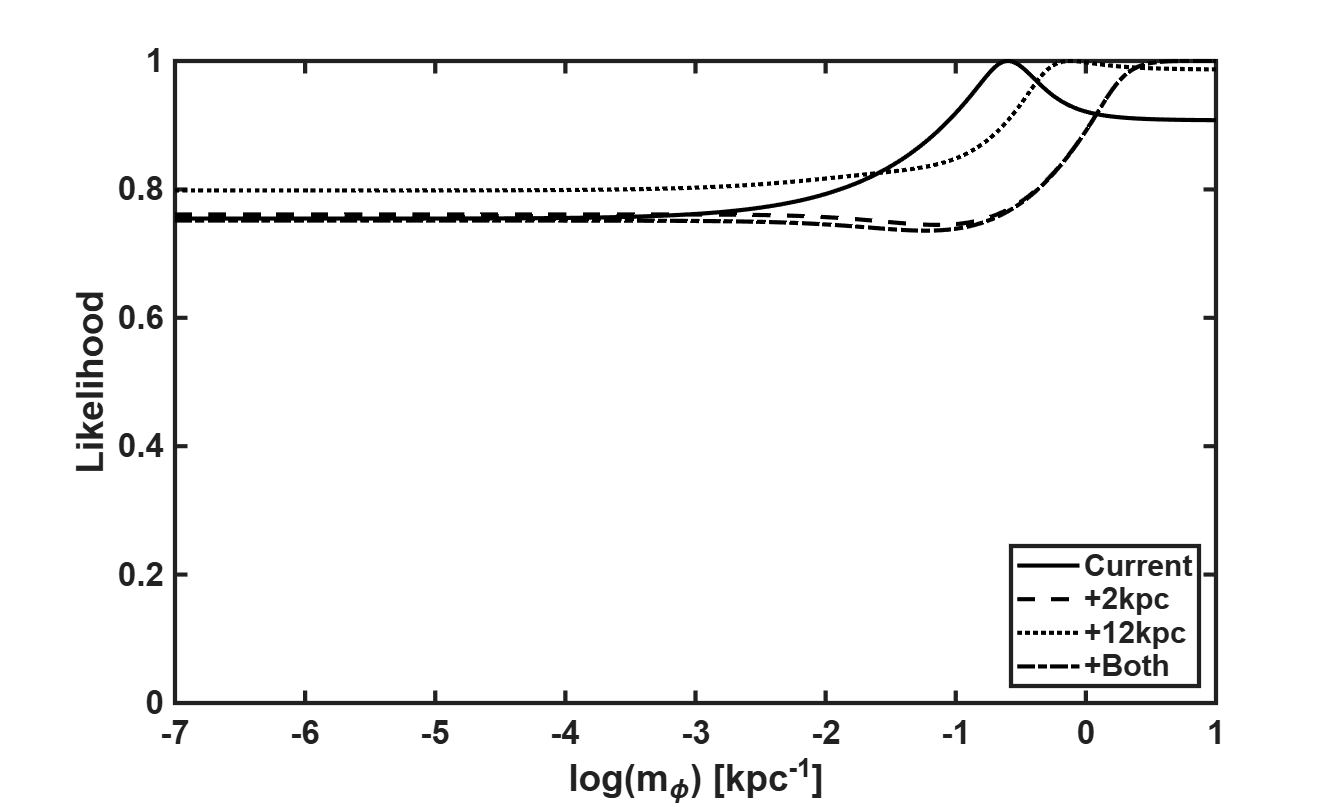}
\caption{Forecast constraints on $Q$ and $m_\phi$ (left and right panels, respectively) for the NFW dark matter profile with wider priors, assuming additional 0.1 ppm measurements of $\Delta\alpha/\alpha$ at Galactocentric distances of 2 and/or 12 kpc.}
\label{fig05}
\end{figure*}
%%%%%%%%%%%%%%%%%%%%%%%%%%%%%%%%%%%%%%%%%%%%%%%%%%%%%%%%%%%%%%%%%%%%%%%%%%%%%%%%%%
\begin{table}
\centering
\begin{tabular}{|c c |}
\hline
Data & Limit \\ 
\hline
Current & -35.2 \\
+ 2 kpc & -35.4 \\
+ 12 kpc & -35.3 \\
+ Both & -35.4 \\
\hline
\end{tabular}
\caption{Upper limits on $\log{Q}$ for the NFW dark matter profile, assuming additional 0.1 ppm measurements of $\Delta\alpha/\alpha$ at Galactocentric distances of 2 and/or 12 kpc and widee priors.}
\label{table2} 
\end{table}
%%%%%%%%%%%%%%%%%%%%%%%%%%%%%%%%%%%%%%%%%%%%%%%%%%%%%%%%%%%%%%%%%%%%%%%%%%%%%%%%%%

Figure \ref{fig05} and Table \ref{table2} summarize how the constraints reported in Section \ref{AlphaRes} are improved, with the same wide priors assumed in that section. One sees that the constraints on $Q$ are only slightly improved, with the measurement towards the Galactic Centre (i.e.\ at 2\,kpc Galactocentric distance) being the more constraining one. As for the scalar field mass, the peak of the likelihood is slightly shifted, but it still not constrained. For the narrower priors the impact of the additional data would be smaller, so these results are not reported.

%%%%%%%%%%%%%%%%%%%%%%%%%%%%%%%%%%%%%%%%%%%%%%%%%%%%%%%%%%%%%%%%%%%%%%%%%%%%%%
\begin{figure*}
\centering
\includegraphics[width=0.32\textwidth,keepaspectratio]{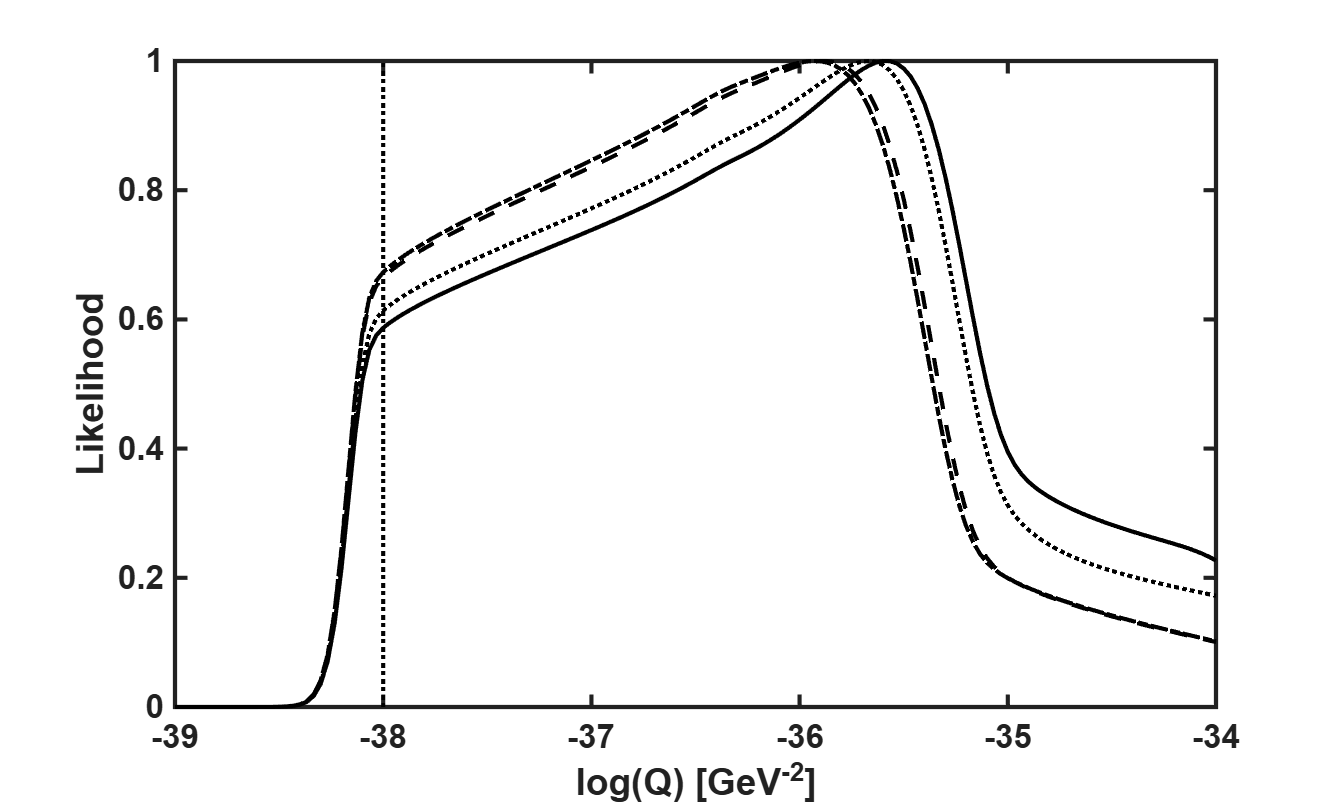}
\includegraphics[width=0.32\textwidth,keepaspectratio]{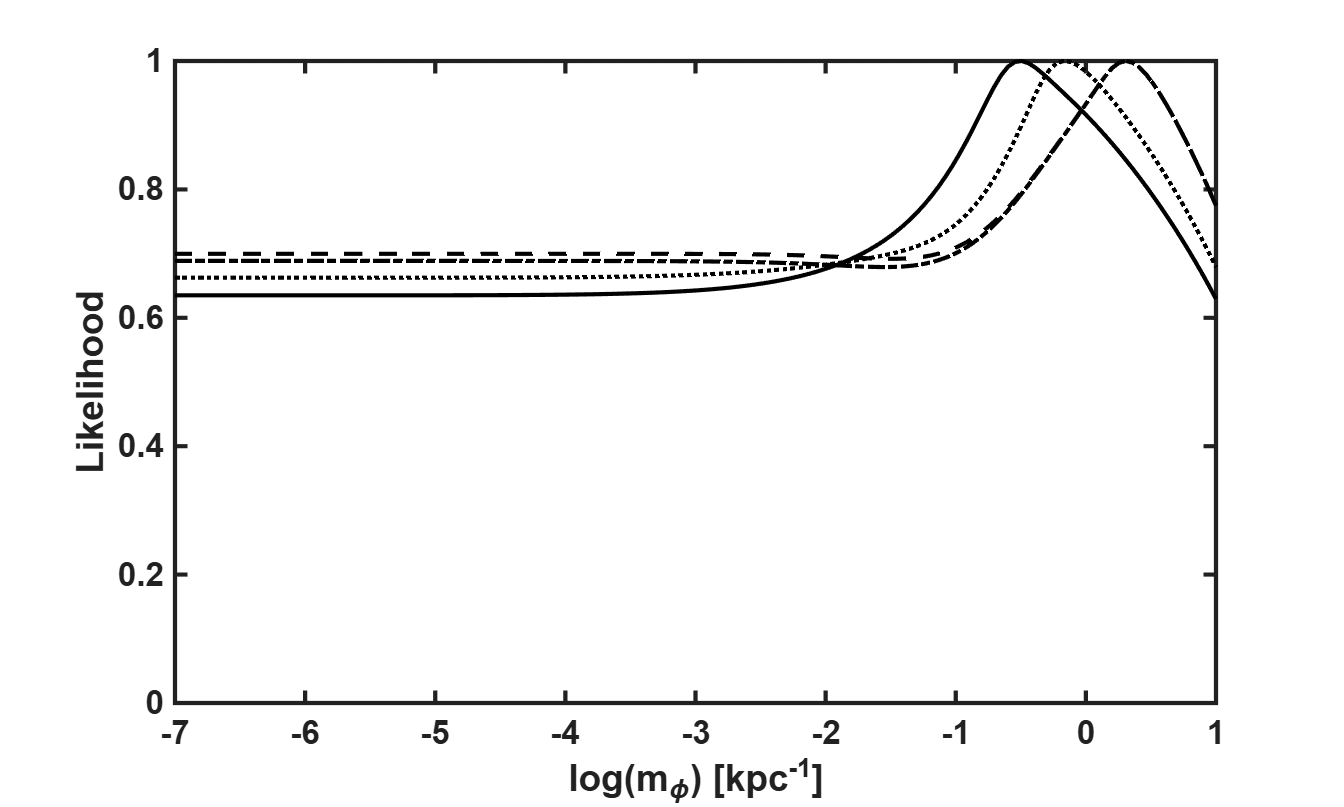}
\includegraphics[width=0.32\textwidth,keepaspectratio]{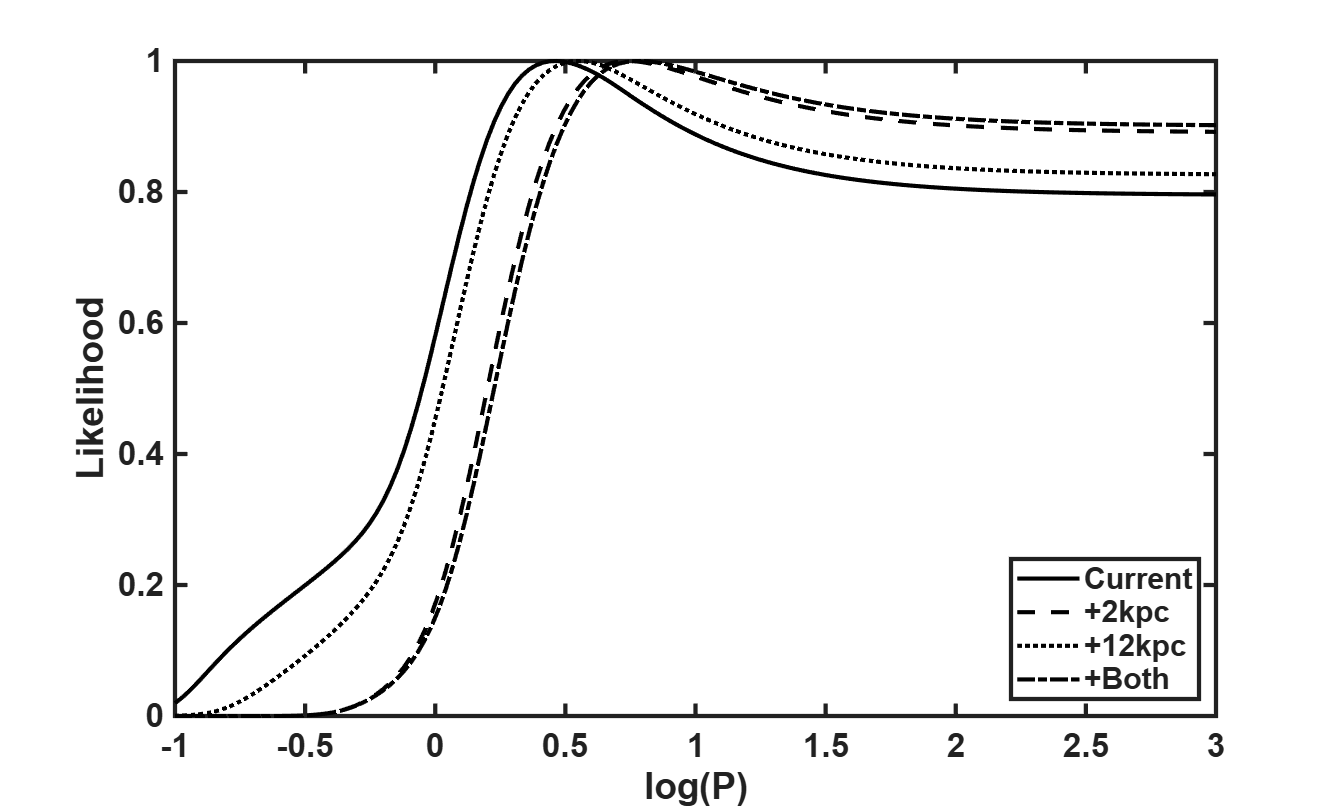}
\caption{Forecast constraints in the 3D $\alpha+\mu$ case, with additional 0.1 ppm measurements of $\Delta\alpha/\alpha$ at Galactocentric distances of 2 and/or 12 kpc for the NFW dark matter profile, assuming the wider priors.}
\label{fig06}
\end{figure*}
%%%%%%%%%%%%%%%%%%%%%%%%%%%%%%%%%%%%%%%%%%%%%%%%%%%%%%%%%%%%%%%%%%%%%%%%%%%%%%
\begin{table}
\centering
\begin{tabular}{|c | c c |}
\hline
Data & $\log{Q}$ &  $\log{P}$  \\ 
\hline
Current & $-35.6^{+0.4}_{-2.3}$ & $>0.01$ \\
+ 2 kpc & $-35.9^{+0.5}_{-2.2}$ & $>0.25$  \\
+ 12 kpc & $-35.7^{+0.4}_{-2.3}$ & $>0.09$ \\
+ Both & $-35.9^{+0.5}_{-2.0}$ & $>0.28$ \\
\hline
\end{tabular}
\caption{Constraints and limits on the model parameter for the NFW dark matter profile, assuming additional 0.1 ppm measurements of $\Delta\alpha/\alpha$ at Galactocentric distances of 2 and/or 12 kpc, for the wide priors.}
\label{table3} 
\end{table}
%%%%%%%%%%%%%%%%%%%%%%%%%%%%%%%%%%%%%%%%%%%%%%%%%%%%%%%%%%%%%%%%%%%%%%%%%%%%%%%%%%

Figure \ref{fig06} and Table \ref{table3} shows analogous forecasts for the case of the extended parameter space, including $\mu$ data and the model parameter $P$, for the wide prior choices. Here there is some impact on the constraints on $Q$ and $P$, limited by the degeneracies between parameters. For the narrow priors, the impact is again quite small. In both cases, we confirm that a measurement towards the Galactic Centre (2\,kpc) is more constraining than a measurement away from it (12\,kpc).

Overall, this shows that an additional measurement with a 0.1 ppm sensitivity (comparable to that of other available measurements) has a modest overall impact. However, the situation would be different if an order of magnitude improvement in sensitivity (i.e., a measurement at the 0.01 ppm level) can be achieved. Appendix \ref{appendix} has analogous forecast plots for this case, and outlines how such a sensitivity might be achieved.

%%%%%%%%%%%%%%%%%%%%%%%%%%%%%%%%%%%%%%%%%%%%%%%%%%%%%%%%%%%%%%%
\section{\label{concl}Conclusions}

We have illustrated how high-resolution astrophysical spectroscopy can provide constraints on fundamental physics paradigms, and extensions of the standard model. Specifically, we have used recent astrophysical tests of the stability of the fine-structure constant and the proton-to-electron mass ratio within the Galaxy to constrain a class of phenomenological models leading to dark sector long-range forces, driven by the spatial dark matter distribution. In particular, we have explored how these astrophysical constraints compare to those available from local experiments, and how they depend on assumptions on the dark matter density profile.

For the current $\alpha$ measurements we find upper limits that, although significant, are three orders of magnitude weaker than the local ones. On the other hand, a joint analysis of $\alpha$ and $\mu$ data leads to a sensitivity that is comparable to, or even slightly better than, the local one. Although it must be emphasized that this joint analysis is subject to additional model-dependent (and phenomenological) assumptions, and that the enhanced sensitivity is aided by the fact that the available $\mu$ measurements statistically prefer a spatial variation (which helps to break degeneracies between model parameters), our analysis does highlight the important role of these astrophysical measurements.

Our analysis also provides useful indications on how the distribution of available measurements impacts the sensitivity of the derived constraints. It is clear that measurements in the two asymptotic limits of the dark matter distribution (the Galactic Centre and the large distance or `vacuum' limit) are essential, but a range of other measurements at various intermediate scales is also important: with a sparse set of measurements one is unable to constrain forces which have short ranges when compared to cosmological scales, e.g. kpc scale forces. That said, the constraints do depend on the assumed dark matter profile; we found that this dependence is a rather mild one, but the combination of local and astrophysical constraints could conceivably be used to distinguish between otherwise similar profiles. Finally, our results motivate efforts towards improving the sensitivity of these astrophysical measurements. Appendix \ref{appendix} briefly discusses some possibilities in this regard.

A question left for future work is that of the broader model dependence. As shown in Fig. \ref{fig01}, in the Davoudiasl \& Giardino model, which we have used throughout this work, and retaining the sign conventions of that work, the fine-structure constant will necessarily have a larger value towards the Galactic center (as compared to the local one), and a smaller value away from it. As was mentioned earlier, in symmetron models \cite{Hinterbichler} the variation of $\alpha$ would have the opposite behavior. It will be interesting to explore the extent to which the two models are representative of this class of spatial variations.

%%%%%%%%%%%%%%%%%%%%%%%%%%%%%%%%%%%%%%%%%%%%%%%%%%%%%%%%%%%

\appendix
\section{\label{appendix_data}Observational data sets}
In this appendix, we show the data we have considered to constrain the Davoudiasl \& Giardino model in this paper. Table \ref{tab:alpha_data} shows  $\frac{\Delta \alpha}{\alpha}$ data while table \ref{table1} describes  $\frac{\Delta \mu}{\mu}$ data.

\begin{table}[h!]
\centering
\begin{tabular}{|l c r @{$\,\pm\,$} l|}
\hline
Label & $r_{GC}$ (kpc) & \multicolumn{2}{c|}{$\Delta\alpha/\alpha$ (ppm)} \\ 
\hline
Sun & $8.20$ & $-0.0154$ & $0.0452$ \\ 
HD 19467 & $8.22$ & $0.0701$ & $0.0563$ \\ 
HD 20782 & $8.21$ & $-0.0405$ & $0.0448$ \\ 
HD 30495 & $8.21$ & $-0.0672$ & $0.2318$ \\ 
HD 45184 & $8.21$ & $0.0256$ & $0.0354$ \\ 
HD 45289 & $8.21$ & $0.0308$ & $0.0439$ \\ 
HD 76151 & $8.21$ & $-0.1383$ & $0.0685$ \\ 
HD 78429 & $8.20$ & $0.0108$ & $0.0348$ \\ 
HD 78660 & $8.23$ & $-0.2244$ & $0.1143$ \\ 
HD 138573 & $8.18$ & $0.1582$ & $0.1988$ \\ 
HD 140538 & $8.19$ & $-0.0094$ & $0.0456$ \\ 
HD 146233 & $8.19$ & $0.0351$ & $0.0309$ \\ 
HD 157347 & $8.18$ & $0.0108$ & $0.0393$ \\ 
HD 171665 & $8.17$ & $-0.1092$ & $0.0693$ \\ 
HD 183658 & $8.17$ & $0.0903$ & $0.1065$ \\ 
HD 220507 & $8.18$ & $0.0619$ & $0.0519$ \\ 
HD 222582 & $8.20$ & $0.0848$ & $0.1407$ \\ 
GC(5 stars) & $0.06$ & $1.00$ & $5.80$ \\ 
QSO & $100.00$ & $-0.510$ & $0.638$ \\ 
\hline
\end{tabular}
\caption{Recent measurements of $\Delta\alpha/\alpha = [\alpha(r)-\alpha_0]/\alpha_0$. The measurements are given in parts per million (ppm), and $r_{GC}$ is the Galactocentric distance.  Data for the Sun and  HD stars are taken from the Supplementary Material in \cite{MurphyG}; the GC results are reported in  \cite{Hees} while the QSO result is from \cite{MurphyQ}. More significant figures are provided to aid reproduction of the results in this paper.}
\label{tab:alpha_data}
\end{table}

\begin{table*}
\centering
\begin{tabular}{|c c c c c |}
\hline
Source & $r_{GC}$ (kpc) & $\Delta\mu/\mu$ (ppm)  & Source & Reference \\ 
\hline
SgrB2(N) & 0.13 & $0.42\pm0.07$ & H & \cite{Vorotyntseva1} \\
SgrB2(N) & 0.13 & $0.21\pm0.06$ & I & \cite{Vorotyntseva2} \\
L1544 & 8.4 & $-0.07\pm0.11$ & I & \cite{Vorotyntseva3} \\
Barnard1 & 8.4 & $0.01\pm0.10$ & I & \cite{Vorotyntseva3} \\
IRAS4A & 8.5 & $0.08\pm0.08$ & I & \cite{Vorotyntseva3} \\
Orion-KL & 8.7 & $0.05\pm0.06$ & H & \cite{Vorotyntseva1} \\
\hline
\end{tabular}
\caption{Recent measurements of $\Delta\mu/\mu=(\mu(r)-\mu_0)/\mu_0$ from Herschel Space Observatory (H) and the IRAM 30-meter telescope (I) archival data. The measurements are given in parts per million (ppm), and $r_{GC}$ is the Galactocentric distance.}
\label{table1} 
\end{table*}
%%%%%%%%%%%%%%%%%%%%%%%%%%%%%%%%%%%%%%%%%%%%%%%%%%%%%%%%%%%%%%%%%%%%%%%%%%%%%%%%%%

\section{\label{appendix}A longer-term forecast}

In Section \ref{future} we made some forecasts for the constraints on the Davoudiasl \& Giardino model afforded by adding a measurement of $\Delta\alpha/\alpha$ with uncertainty 0.1\,ppm at 2\,kpc and/or 12\,kpc from the Galactic Centre via the stellar twins approach. As previously argued, this uncertainty is plausible for a sample of distant stars -- perhaps more luminous giant stars -- observed for a total of $\sim$100\,h on the VLT. However, this assumes that the same number of (pairs of) transitions are used to measure $\Delta\alpha/\alpha$ between stars. In the existing stellar twins analyses, only 17 pairs of transitions were utilized because only the 22 transitions have had their sensitivities to $\alpha$ variation computed \cite{Dzuba22,MurphyG,Berke}. However, at least 142 more useful transitions were identified by \cite{Berke}; if their $\alpha$-sensitivities can be computed in future then that will unlock a factor of $\sim$3 sensitivity gain in $\Delta\alpha/\alpha$ from the same spectra. We should also expect a further factor of $\sim$3.5 gain if the same sample of distant stars is observed with the future ANDES spectrograph on ESO's 39-metre Extremely Large Telescope currently under construction \cite{Marconi24,ANDES}. Altogether, we can reasonably forecast an order of magnitude improvement in the uncertainty on $\Delta\alpha/\alpha$, from 0.1 to 0.01\,ppm from these gains in future. We note that achieving such high precision is non-trivial from the perspective of spectrograph calibration; however, just like the HARPS spectrograph on the ESO 3.6-metre telescope, which provided the existing solar twin measurements of $\Delta\alpha/\alpha$, the ANDES spectrograph will be highly stabilised and precisely calibrated with a laser frequency comb \cite{ANDES}. This should ensure that instrumental systematic errors contribute significantly less than 0.01\,ppm uncertainty to stellar twin measurements of $\Delta\alpha/\alpha$.
 
\begin{figure*}
\centering
\includegraphics[width=0.49\textwidth,keepaspectratio]{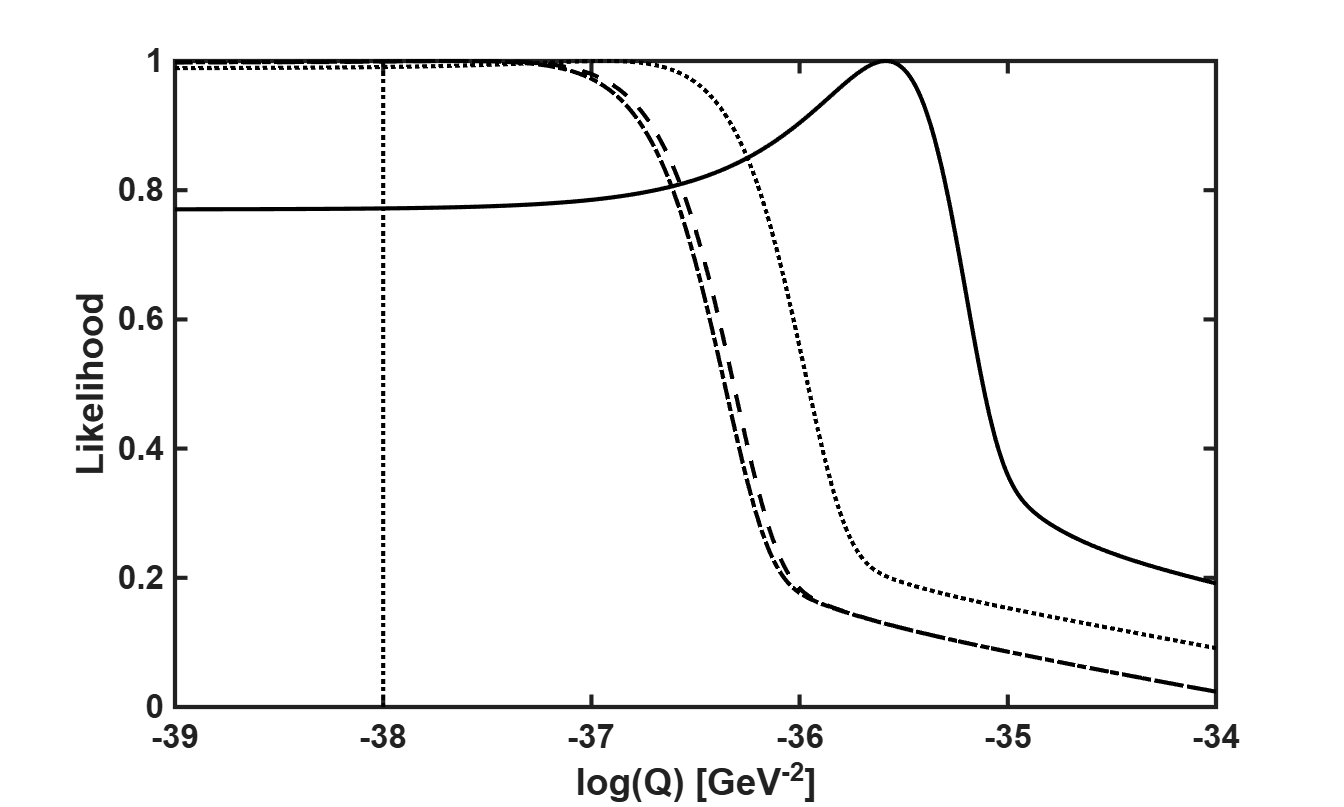}
\includegraphics[width=0.49\textwidth,keepaspectratio]{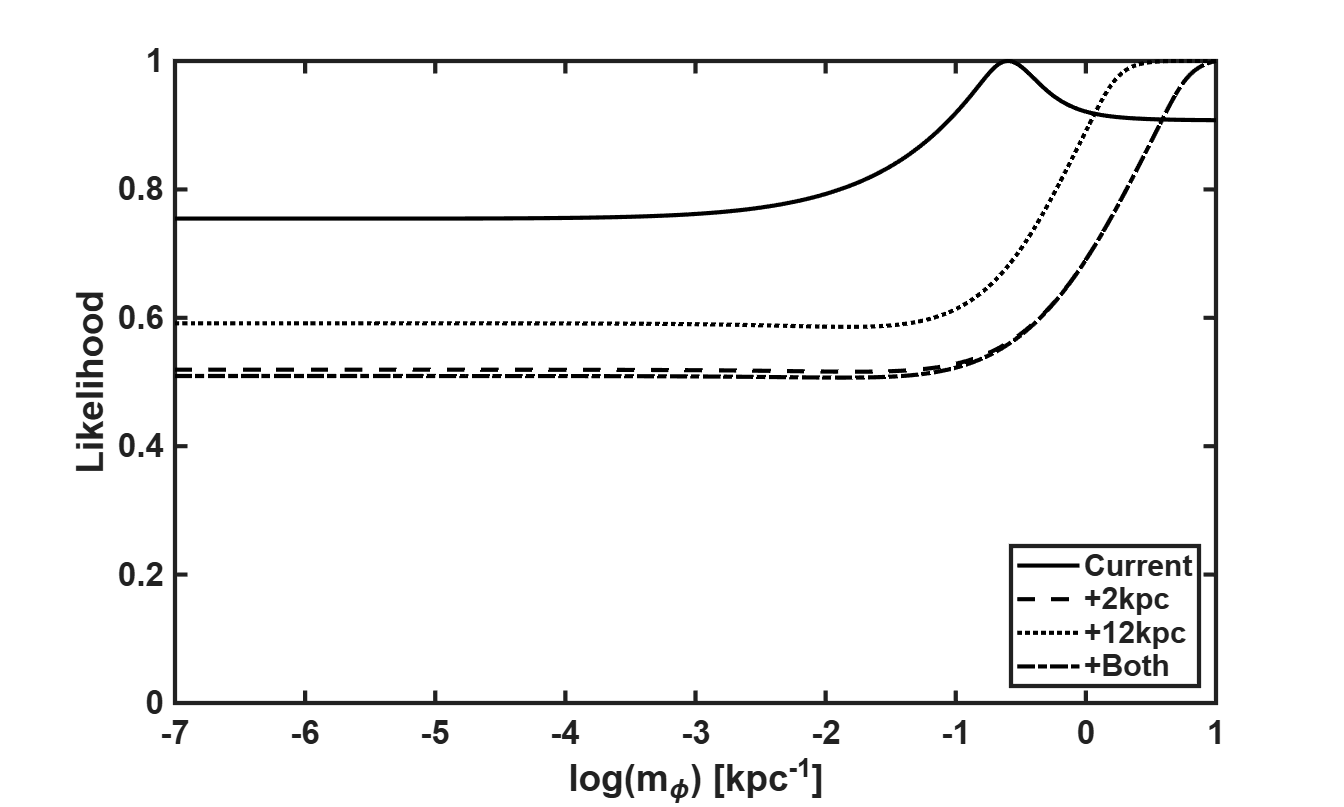}
\caption{Forecast constraints on $Q$ and $m_\phi$ (left and right panels, respectively) for the NFW dark matter profile with wider priors, assuming additional 0.01 ppm measurements of $\Delta\alpha/\alpha$ at Galactocentric distances of 2 and/or 12 kpc. This should be compared to Figs. \ref{fig02} and \ref{fig05}.}
\label{fig07}
\end{figure*}

\begin{figure*}
\centering
\includegraphics[width=0.32\textwidth,keepaspectratio]{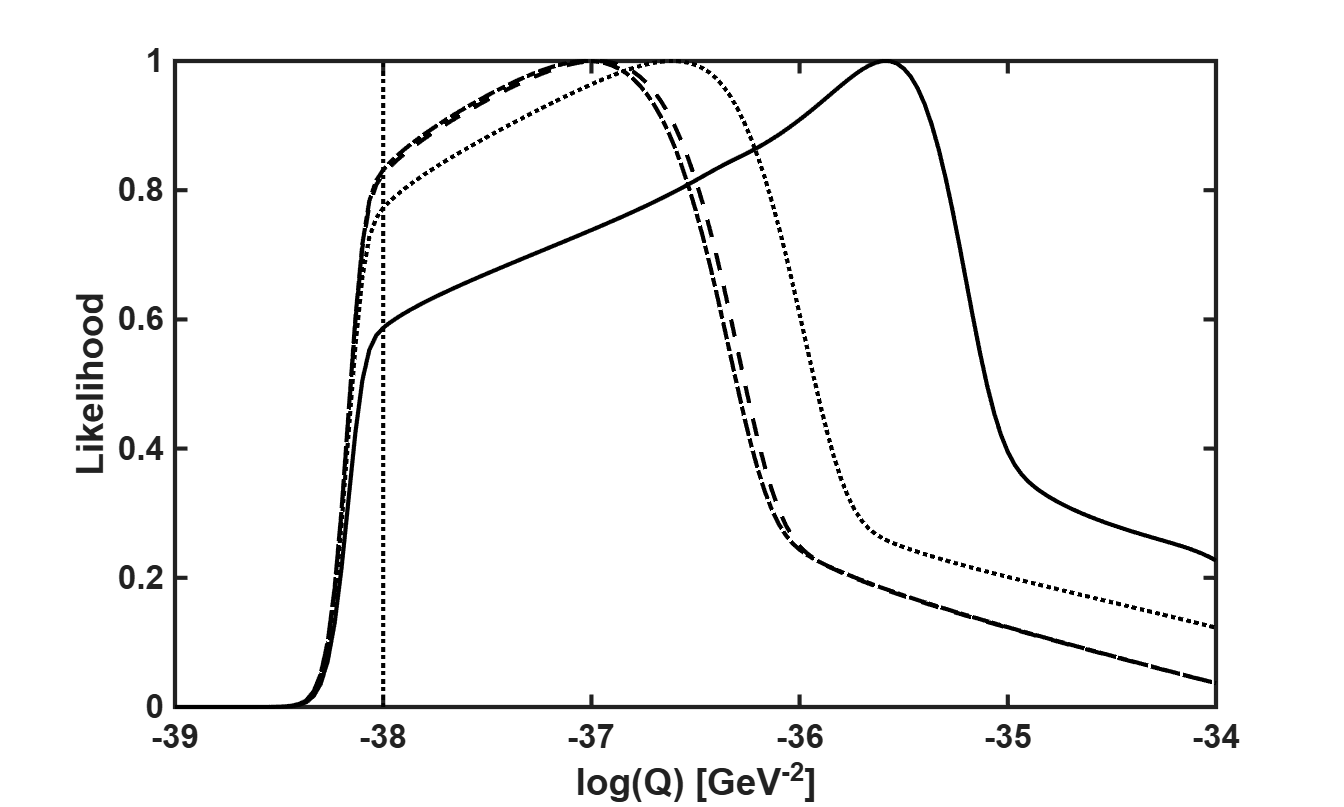}
\includegraphics[width=0.32\textwidth,keepaspectratio]{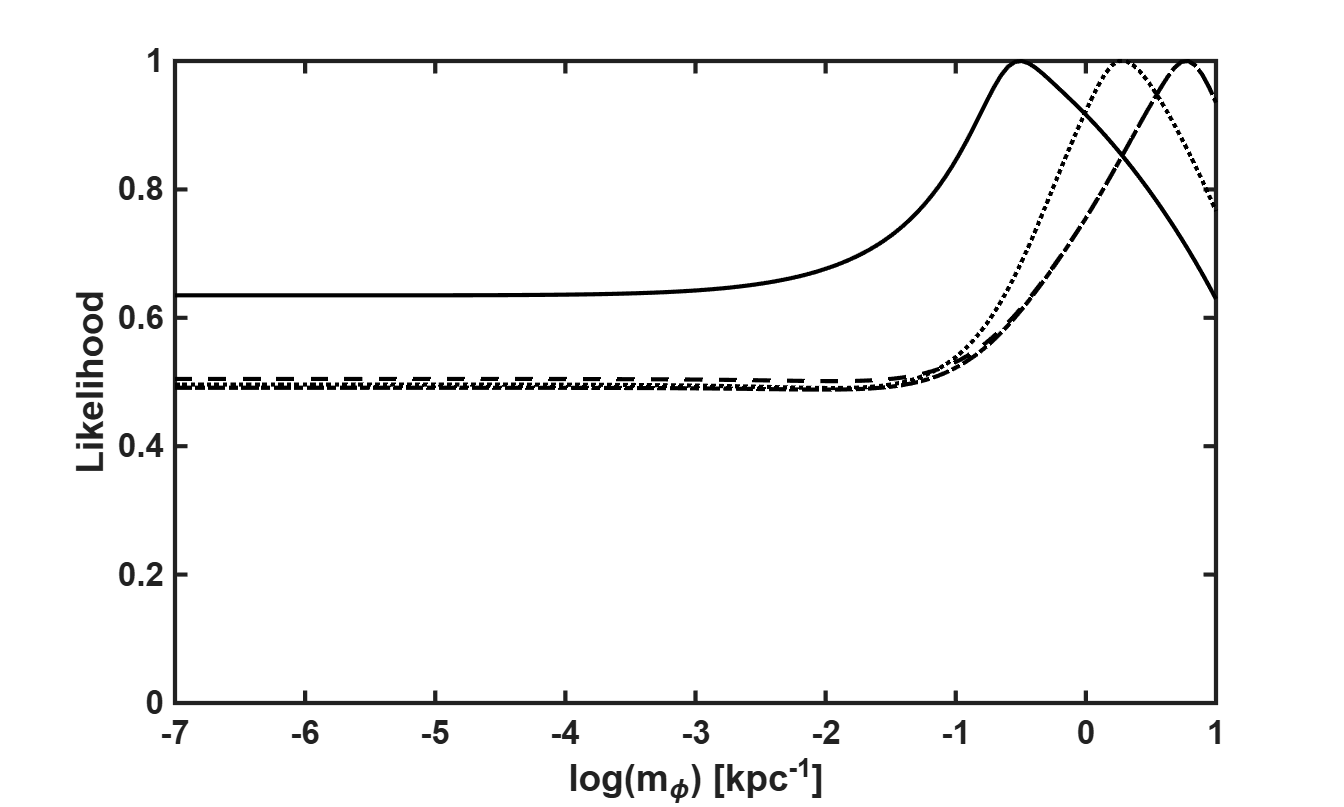}
\includegraphics[width=0.32\textwidth,keepaspectratio]{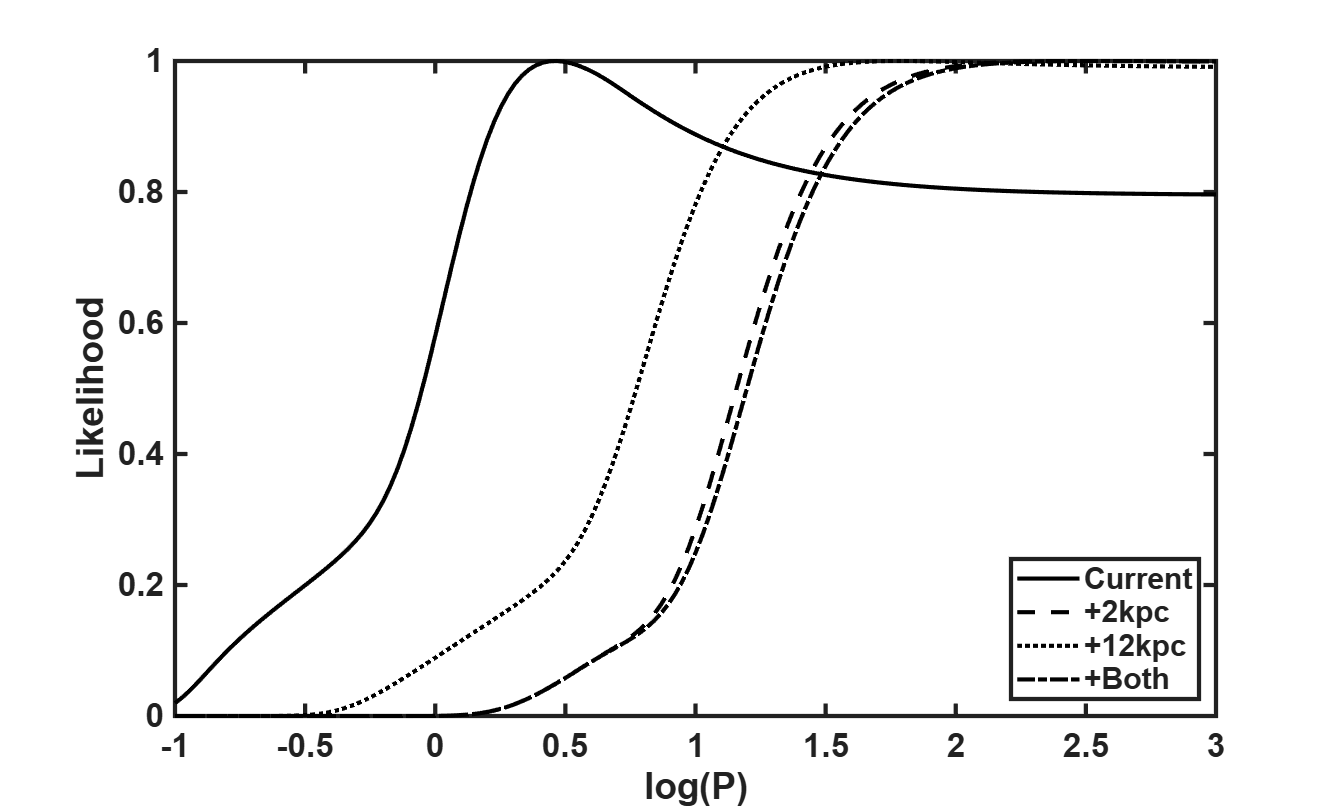}
\caption{Forecast constraints in the 3D $\alpha+\mu$ case, with additional 0.01 ppm measurements of $\Delta\alpha/\alpha$ at Galactocentric distances of 2 and/or 12 kpc for the NFW dark matter profile, assuming the wide priors. This should be compared to Figs. \ref{fig03} and \ref{fig06}.}
\label{fig08}
\end{figure*}

Figures \ref{fig07} and \ref{fig08} show forecast constraints, analogous to those of Figs. \ref{fig05} and \ref{fig06}, assuming a future 0.01 ppm measurement of $\alpha$ at Galactocentric distances of 2 and/or 12 kpc. The impact of this measurement is now very significant for the case of the wider priors, especially for $Q$ and $P$. On the other hand, for the narrow priors the impact is still modest, due to the fact that we have made the conservative assumption of a null result for the additional measurement(s) of $\alpha$---the limits on the model parameters are not changed, and only the value of the reduced chi-square is impacted. The situation would be different in the event of a detection of an $\alpha$ but such forecasts would be more model-dependent and are too speculative at this stage. It remains the case that a measurement towards the Galactic Centre is more constraining than one with the same sensitivity but in the opposite direction.

%%%%%%%%%%%%%%%%%%%%%%%%%%%%%%%%%%%%%%%%%%%%%%%%%%%%%%%%%%%%%%%%%%%%%%%%%%%%%%
%%%%%%%%%%%%%%%%%%%%%%%%%%%%%%%%%%%%%%%%%%%%%%%%%%%%%%%%%%%%%%%%%%%%%%%%%%%%%%%%%%
%%%%%%%%%%%%%%%%%%%%%%%%%%%%%%%%%%%%%%%%%%%%%%%%%%%%%%%%%%%%%%%%%%%%%%%%%%%%%%
%%%%%%%%%%%%%%%%%%%%%%%%%%%%%%%%%%%%%%%%%%%%%%%%%%%%%%%%%%%%%%%%%%%%%%%%%%%%%%

\begin{acknowledgements}
Discussions on this topic with Chlo\'e Barjou-Delayre and Hooman Davoudiasl are gratefully acknowledged.

This work was financed by Portuguese funds through FCT (Funda\c c\~ao para a Ci\^encia e a Tecnologia) in the framework of the project 2022.04048.PTDC (Phi in the Sky, DOI 10.54499/2022.04048.PTDC). CJM also acknowledges FCT and POCH/FSE (EC) support through Investigador FCT Contract 2021.01214.CEECIND/CP1658/CT0001 (DOI 10.54499/2021.01214.CEECIND/CP1658/CT0001). AM acknowledges financial support from Programa Joves i Ci\`encia, funded by Fundaci\'o Catalunya-La Pedrera (Spain). S.L. is supported by grant PIP 11220200100729CO CONICET  and grant 20020170100129BA UBACYT. MTM acknowledges the support of the Australian Research Council through the Australian Research Council Centre of Excellence in Optical Microcombs for Breakthrough Science (project number CE230100006) funded by the Australian Government. This work used computational resources from UNC Supercómputo (CCAD), which is part of SNCAD, Argentina.
\end{acknowledgements}

\bibliography{galaxy} % your references Yourfile.bib

@article{Taylor,
    author = "Taylor, T. R. and Veneziano, G.",
    title = "{Dilaton Couplings at Large Distances}",
    reportNumber = "CERN-TH-5116-88, FERMILAB-PUB-88-089-T",
    doi = "10.1016/0370-2693(88)91290-7",
    journal = "Phys. Lett. B",
    volume = "213",
    pages = "450--454",
    year = "1988"
}

@article{Uzan,
    author = "Uzan, Jean-Philippe",
    title = "{Fundamental constants: from measurement to the universe, a window on gravitation and cosmology}",
    eprint = "2410.07281",
    archivePrefix = "arXiv",
    primaryClass = "astro-ph.CO",
    doi = "10.1007/s41114-025-00059-y",
    journal = "Living Rev. Rel.",
    volume = "28",
    number = "1",
    pages = "6",
    year = "2025"
}

@article{ROPP,
      author         = "Martins, C. J. A. P.",
      title          = "{The status of varying constants: a review of the
                        physics, searches and implications}",
      journal        = "Rep. Prog. Phys.",
      volume         = "80",
      year           = "2017",
      pages          = "126902",
      doi            = "10.1088/1361-6633/aa860e",
      eprint         = "1709.02923",
      archivePrefix  = "arXiv",
      primaryClass   = "astro-ph.CO",
      SLACcitation   = "%%CITATION = ARXIV:1709.02923;%%"
}

@article{Dias,
    author = {Dias, J. D. F. and Sch{\"o}neberg, Nils and Vacher, L{\'e}o and Martins, C. J. A. P. and Vinzl, Samy},
    title = "{A speed limit on tachyon fields from cosmological and fine-structure data}",
    eprint = "2409.15238",
    archivePrefix = "arXiv",
    primaryClass = "gr-qc",
    doi = "10.1088/1475-7516/2024/11/030",
    journal = "JCAP",
    volume = "11",
    pages = "030",
    year = "2024"
}

@article{Peebles,
    author = "Peebles, Phillip James E.",
    title = "{Anomalies in physical cosmology}",
    eprint = "2208.05018",
    archivePrefix = "arXiv",
    primaryClass = "astro-ph.CO",
    doi = "10.1016/j.aop.2022.169159",
    journal = "Annals Phys.",
    volume = "447",
    pages = "169159",
    year = "2022"
}

@article{Davoudiasl,
    author = "Davoudiasl, Hooman and Giardino, Pier Paolo",
    title = "{Variation of $\alpha$ from a Dark Matter Force}",
    eprint = "1804.01098",
    archivePrefix = "arXiv",
    primaryClass = "hep-ph",
    doi = "10.1016/j.physletb.2018.11.041",
    journal = "Phys. Lett. B",
    volume = "788",
    pages = "270--273",
    year = "2019"
}

@article{MurphyQ,
    author = "Murphy, Michael T. and others",
    title = "{Fundamental physics with ESPRESSO: Precise limit on variations in the fine-structure constant towards the bright quasar HE 0515$-$4414}",
    eprint = "2112.05819",
    archivePrefix = "arXiv",
    primaryClass = "astro-ph.CO",
    doi = "10.1051/0004-6361/202142257",
    journal = "Astron. Astrophys.",
    volume = "658",
    pages = "A123",
    year = "2022"
}

@article{Hees,
    author = "Hees, A. and others",
    title = "{Search for a Variation of the Fine Structure Constant around the Supermassive Black Hole in Our Galactic Center}",
    eprint = "2002.11567",
    archivePrefix = "arXiv",
    primaryClass = "astro-ph.GA",
    doi = "10.1103/PhysRevLett.124.081101",
    journal = "Phys. Rev. Lett.",
    volume = "124",
    number = "8",
    pages = "081101",
    year = "2020"
}

@article{Berke,
    author = "Berke, Daniel A. and Murphy, Michael T. and Flynn, Chris and Liu, Fan",
    title = "{Probing Galactic variations in the fine-structure constant using solar twin stars: methodology and results}",
    eprint = "2210.08275",
    archivePrefix = "arXiv",
    primaryClass = "astro-ph.SR",
    doi = "10.1093/mnras/stac2458",
    journal = "Mon. Not. Roy. Astron. Soc.",
    volume = "519",
    number = "1",
    pages = "1238--1252",
    year = "2023"
}

@article{MurphyG,
    author = "Murphy, Michael T. and Berke, Daniel A. and Liu, Fan and Flynn, Chris and Lehmann, Christian and Dzuba, Vladimir A. and Flambaum, Victor V.",
    title = "{A limit on variations in the fine-structure constant from spectra of nearby Sun-like stars}",
    eprint = "2211.05150",
    archivePrefix = "arXiv",
    primaryClass = "astro-ph.SR",
    doi = "10.1126/science.abi9232",
    journal = "Science",
    volume = "378",
    number = "6620",
    pages = "abi9232",
    year = "2022"
}

@article{Coc,
    author = "Coc, Alain and Nunes, Nelson J. and Olive, Keith A. and Uzan, Jean-Philippe and Vangioni, Elisabeth",
    title = "{Coupled Variations of Fundamental Couplings and Primordial Nucleosynthesis}",
    eprint = "astro-ph/0610733",
    archivePrefix = "arXiv",
    reportNumber = "UMN-TH-2526-06, FTPI-MINN-06-36",
    doi = "10.1103/PhysRevD.76.023511",
    journal = "Phys. Rev. D",
    volume = "76",
    pages = "023511",
    year = "2007"
}

@article{NFW,
    author = "Navarro, Julio F. and Frenk, Carlos S. and White, Simon D. M.",
    title = "{A Universal density profile from hierarchical clustering}",
    eprint = "astro-ph/9611107",
    archivePrefix = "arXiv",
    doi = "10.1086/304888",
    journal = "Astrophys. J.",
    volume = "490",
    pages = "493--508",
    year = "1997"
}

@article{Burkert,
    author = "Burkert, A.",
    title = "{The Structure of dark matter halos in dwarf galaxies}",
    eprint = "astro-ph/9504041",
    archivePrefix = "arXiv",
    doi = "10.1086/309560",
    journal = "Astrophys. J. Lett.",
    volume = "447",
    pages = "L25",
    year = "1995"
}

@article{Vorotyntseva1,
    author = "Vorotyntseva, J. S. and Levshakov, S. A.",
    title = "{Indication of the Electron-to-Proton Mass Ratio Variation in the Galaxy}",
    eprint = "2503.17665",
    archivePrefix = "arXiv",
    primaryClass = "astro-ph.GA",
    doi = "10.1134/S0021364025606025",
    journal = "JETP Lett.",
    volume = "121",
    number = "8",
    pages = "589--594",
    year = "2025"
}

@article{Vorotyntseva2,
    author = "Vorotyntseva, J. S. and Levshakov, S. A. and Henkel, C.",
    title = "{Indications of Electron-to-Proton Mass Ratio Variations in the Galaxy. II. 3 mm Methanol Lines Toward Sgr B2(N) and (M)}",
    eprint = "2506.04258",
    archivePrefix = "arXiv",
    primaryClass = "astro-ph.GA",
    doi = "10.1134/S0021364025608668",
    journal = "JETP Lett.",
    volume = "122",
    number = "11",
    pages = "715--722",
    year = "2025"
}

@article{Berge,
    author = "Berg{\'e}, Joel and Brax, Philippe and M{\'e}tris, Gilles and Pernot-Borr{\`a}s, Martin and Touboul, Pierre and Uzan, Jean-Philippe",
    title = "{MICROSCOPE Mission: First Constraints on the Violation of the Weak Equivalence Principle by a Light Scalar Dilaton}",
    eprint = "1712.00483",
    archivePrefix = "arXiv",
    primaryClass = "gr-qc",
    doi = "10.1103/PhysRevLett.120.141101",
    journal = "Phys. Rev. Lett.",
    volume = "120",
    number = "14",
    pages = "141101",
    year = "2018"
}

@article{Fayet,
    author = "Fayet, Pierre",
    title = "{MICROSCOPE limits for new long-range forces and implications for unified theories}",
    eprint = "1712.00856",
    archivePrefix = "arXiv",
    primaryClass = "hep-ph",
    reportNumber = "LPTENS-17-33",
    doi = "10.1103/PhysRevD.97.055039",
    journal = "Phys. Rev. D",
    volume = "97",
    number = "5",
    pages = "055039",
    year = "2018"
}

@article{Hinterbichler,
    author = "Hinterbichler, Kurt and Khoury, Justin",
    title = "{Symmetron Fields: Screening Long-Range Forces Through Local Symmetry Restoration}",
    eprint = "1001.4525",
    archivePrefix = "arXiv",
    primaryClass = "hep-th",
    doi = "10.1103/PhysRevLett.104.231301",
    journal = "Phys. Rev. Lett.",
    volume = "104",
    pages = "231301",
    year = "2010"
}

@article{Vorotyntseva3,
    author = "Vorotyntseva, J. S. and Levshakov, S. A. and Kozlov, M. G.",
    title = "{Acetaldehyde as a molecule for testing variations of electron-to-proton mass ratio}",
    eprint = "2512.21052",
    archivePrefix = "arXiv",
    primaryClass = "physics.atom-ph",
    doi = "10.1103/skd2-njlc",
    journal = "Phys. Rev. A",
    volume = "113",
    number = "1",
    pages = "012821",
    year = "2026"
}

@article{Nakashima,
    author = "Nakashima, Masahiro and Ichikawa, Kazuhide and Nagata, Ryo and Yokoyama, Jun'ichi",
    title = "{Constraining the time variation of the coupling constants from cosmic microwave background: effect of \textbackslash{}Lambda\_{QCD}}",
    eprint = "0910.0742",
    archivePrefix = "arXiv",
    primaryClass = "astro-ph.CO",
    reportNumber = "RESCEU-25-09",
    doi = "10.1088/1475-7516/2010/01/030",
    journal = "JCAP",
    volume = "01",
    pages = "030",
    year = "2010"
}

@article{Lee,
    author = "Lee, Taekoon",
    title = "{A model for time-evolution of coupling constants}",
    eprint = "2310.13308",
    archivePrefix = "arXiv",
    primaryClass = "hep-ph",
    doi = "10.1016/j.physletb.2023.138424",
    journal = "Phys. Lett. B",
    volume = "849",
    pages = "138424",
    year = "2024"
}

@article{Abuter,
    author = "Abuter, R. and others",
    collaboration = "Gravity",
    title = "{A geometric distance measurement to the Galactic center black hole with 0.3{\%} uncertainty}",
    eprint = "1904.05721",
    archivePrefix = "arXiv",
    primaryClass = "astro-ph.GA",
    doi = "10.1051/0004-6361/201935656",
    journal = "Astron. Astrophys.",
    volume = "625",
    year = "2019"
}

@article{ANDES,
    author = "Martins, C. J. A. P. and others",
    collaboration = "ANDES",
    title = "{Cosmology and fundamental physics with the ELT-ANDES spectrograph}",
    eprint = "2311.16274",
    archivePrefix = "arXiv",
    primaryClass = "astro-ph.CO",
    doi = "10.1007/s10686-024-09928-w",
    journal = "Exper. Astron.",
    volume = "57",
    number = "1",
    pages = "5",
    year = "2024"
}

@article{Planck:2018vyg,
    author = "Aghanim, N. and others",
    collaboration = "Planck",
    title = "{Planck 2018 results. VI. Cosmological parameters}",
    eprint = "1807.06209",
    archivePrefix = "arXiv",
    primaryClass = "astro-ph.CO",
    doi = "10.1051/0004-6361/201833910",
    journal = "Astron. Astrophys.",
    volume = "641",
    pages = "A6",
    year = "2020",
    note = "[Erratum: Astron.Astrophys. 652, C4 (2021)]"
}

@ARTICLE{2022ApJ...934L...7R,
       author = {{Riess}, Adam G. and {Yuan}, Wenlong and {Macri}, Lucas M. and {Scolnic}, Dan and {Brout}, Dillon and {Casertano}, Stefano and {Jones}, David O. and {Murakami}, Yukei and {Anand}, Gagandeep S. and {Breuval}, Louise and {Brink}, Thomas G. and {Filippenko}, Alexei V. and {Hoffmann}, Samantha and {Jha}, Saurabh W. and {D'arcy Kenworthy}, W. and {Mackenty}, John and {Stahl}, Benjamin E. and {Zheng}, WeiKang},
        title = "{A Comprehensive Measurement of the Local Value of the Hubble Constant with 1 km s$^{-1}$ Mpc$^{-1}$ Uncertainty from the Hubble Space Telescope and the SH0ES Team}",
      journal = {Ap. J. Lett.},
         year = 2022,
        month = jul,
       volume = {934},
       number = {1},
          eid = {L7},
        pages = {L7},
          doi = {10.3847/2041-8213/ac5c5b},
archivePrefix = {arXiv},
       eprint = {2112.04510},
 primaryClass = {astro-ph.CO},
       adsurl = {https://ui.adsabs.harvard.edu/abs/2022ApJ...934L...7R}
}

@ARTICLE{2023PhRvL.130p1003L,
       author = {{Lee}, Nanoom and {Ali-Ha{\"\i}moud}, Yacine and {Sch{\"o}neberg}, Nils and {Poulin}, Vivian},
        title = "{What It Takes to Solve the Hubble Tension through Modifications of Cosmological Recombination}",
      journal = {\prl},
         year = 2023,
        month = apr,
       volume = {130},
       number = {16},
          eid = {161003},
        pages = {161003},
          doi = {10.1103/PhysRevLett.130.161003},
archivePrefix = {arXiv},
       eprint = {2212.04494},
 primaryClass = {astro-ph.CO},
       adsurl = {https://ui.adsabs.harvard.edu/abs/2023PhRvL.130p1003L}
}

@ARTICLE{2015PhRvC..92a4319D,
       author = {{Davis}, Edward D. and {Hamdan}, Leila},
        title = "{Reappraisal of the limit on the variation in {\ensuremath{\alpha}} implied by the Oklo natural fission reactors}",
      journal = {\prc},
         year = 2015,
        month = jul,
       volume = {92},
       number = {1},
          eid = {014319},
        pages = {014319},
          doi = {10.1103/PhysRevC.92.014319},
archivePrefix = {arXiv},
       eprint = {1503.06011},
 primaryClass = {nucl-th},
       adsurl = {https://ui.adsabs.harvard.edu/abs/2015PhRvC..92a4319D}
}

@article{Filzinger:2023zrs,
    author = {Filzinger, M. and D{\"o}rscher, S. and Lange, R. and Klose, J. and Steinel, M. and Benkler, E. and Peik, E. and Lisdat, C. and Huntemann, N.},
    title = "{Improved Limits on the Coupling of Ultralight Bosonic Dark Matter to Photons from Optical Atomic Clock Comparisons}",
    eprint = "2301.03433",
    archivePrefix = "arXiv",
    primaryClass = "physics.atom-ph",
    doi = "10.1103/PhysRevLett.130.253001",
    journal = "Phys. Rev. Lett.",
    volume = "130",
    number = "25",
    pages = "253001",
    year = "2023"
}

@ARTICLE{Flambaum_2007PhRvL..98x0801F,
       author = {{Flambaum}, V.~V. and {Kozlov}, M.~G.},
        title = "{Limit on the Cosmological Variation of m$_{p}$/m$_{e}$ from the Inversion Spectrum of Ammonia}",
      journal = {Phys. Rev. Lett.},
         year = 2007,
        month = jun,
       volume = {98},
       number = {24},
          eid = {240801},
        pages = {240801},
          doi = {10.1103/PhysRevLett.98.240801},
archivePrefix = {arXiv},
       eprint = {0704.2301},
 primaryClass = {astro-ph},
       adsurl = {https://ui.adsabs.harvard.edu/abs/2007PhRvL..98x0801F}
}

@ARTICLE{Murphy_2008Sci...320.1611M,
       author = {{Murphy}, Michael T. and {Flambaum}, Victor V. and
         {Muller}, S{\'e}bastien and {Henkel}, Christian},
        title = "{Strong Limit on a Variable Proton-to-Electron Mass Ratio from Molecules in the Distant Universe}",
      journal = {Science},
         year = 2008,
        month = jun,
       volume = {320},
       number = {5883},
        pages = {1611},
          doi = {10.1126/science.1156352},
archivePrefix = {arXiv},
       eprint = {0806.3081},
 primaryClass = {astro-ph},
       adsurl = {https://ui.adsabs.harvard.edu/abs/2008Sci...320.1611M}
}

@article{Schoneberg,
    author = {Sch{\"o}neberg, Nils and Franco Abell{\'a}n, Guillermo and P{\'e}rez S{\'a}nchez, Andrea and Witte, Samuel J. and Poulin, Vivian and Lesgourgues, Julien},
    title = "{The H0 Olympics: A fair ranking of proposed models}",
    eprint = "2107.10291",
    archivePrefix = "arXiv",
    primaryClass = "astro-ph.CO",
    doi = "10.1016/j.physrep.2022.07.001",
    journal = "Phys. Rept.",
    volume = "984",
    pages = "1--55",
    year = "2022"
}

@article{Vorotyntseva4,
    author = "Vorotyntseva, J. S. and Levshakov, S. A.",
    title = "{Indications of Electron-to-Proton Mass Ratio Variations in the Galaxy. III. 0.6 mm Methanol Lines Toward Sgr B2(N) and Orion-KL}",
    eprint = "2603.05990",
    archivePrefix = "arXiv",
    primaryClass = "astro-ph.GA",
    doi = "10.1134/S0021364026600345",
    journal = "JETP Lett.",
    volume = "123",
    number = "7",
    pages = "433--443",
    year = "2026"
}

@ARTICLE{Dzuba22,
       author = {{Dzuba}, V.~A. and {Flambaum}, V.~V. and {Murphy}, M.~T. and {Berke}, D.~A.},
        title = "{Relativistic frequency shifts in Cr, Ti, Fe, Ni, Ca, Na, and V to search for variations in the fine-structure constant}",
      journal = {\pra},
         year = 2022,
        month = jun,
       volume = {105},
       number = {6},
          eid = {062809},
        pages = {062809},
          doi = {10.1103/PhysRevA.105.062809},
archivePrefix = {arXiv},
       eprint = {2204.00131},
 primaryClass = {physics.atom-ph},
       adsurl = {https://ui.adsabs.harvard.edu/abs/2022PhRvA.105f2809D}
}

@INPROCEEDINGS{Marconi24,
       author = {{Marconi}, A. and {Abreu}, M. and {Adibekyan}, V. and {Alberti}, V. and {Albrecht}, S. and {Alcaniz}, J. and {Aliverti}, M. and {Allende Prieto}, C. and {Alvarado-Gomez}, J.~D. and {Alves}, C.~S. and {Amado}, P.~J. and {Amate}, M. and {Andersen}, M.~I. and {Antoniucci}, S. and {Artigau}, E. and {Bailet}, C. and {Baker}, C. and {Baldini}, V. and {Balestra}, A. and {Barnes}, S.~A. and {Baron}, F. and {Barros}, S.~C.~C. and {Bauer}, S.~M. and {Beaulieu}, M. and {Bellido-Tirado}, O. and {Benneke}, B. and {Bensby}, T. and {Bergin}, E.~A. and {Berio}, P. and {Biazzo}, K. and {Bigot}, L. and {Bik}, A. and {Birkby}, J.~L. and {Blind}, N. and {Boebion}, O. and {Boisse}, I. and {Bolmont}, E. and {Bolton}, J.~S. and {Bonaglia}, M. and {Bonfils}, X. and {Bonhomme}, L. and {Borsa}, F. and {Bouret}, J.-C. and {Brandeker}, A. and {Brandner}, W. and {Broeg}, C.~H. and {Brogi}, M. and {Brousseau}, D. and {Brucalassi}, A. and {Brynnel}, J. and {Buchhave}, L.~A. and {Buscher}, D.~F. and {Cabona}, L. and {Cabral}, A. and {Calderone}, G. and {Calvo-Ortega}, R. and {Cantalloube}, F. and {Canto Martins}, B.~L. and {Carbonaro}, L. and {Caujolle}, Y. and {Chauvin}, G. and {Chazelas}, B. and {Cheffot}, A.-L. and {Cheng}, Y.~S. and {Chiavassa}, A. and {Christensen}, L. and {Cirami}, R. and {Cirasuolo}, M. and {Cook}, N.~J. and {Cooke}, R.~J. and {Coretti}, I. and {Covino}, S. and {Cowan}, N. and {Cresci}, G. and {Cristiani}, S. and {Cunha Parro}, V. and {Cupani}, G. and {D'Odorico}, V. and {Dadi}, K. and {de Castro Le{\~a}o}, I. and {De Cia}, A. and {De Medeiros}, J.~R. and {Debras}, F. and {Debus}, M. and {Delorme}, A. and {Demangeon}, O. and {Derie}, F. and {Dessauges-Zavadsky}, M. and {Di Marcantonio}, P. and {Di Stefano}, S. and {Dionies}, F. and {Domiciano de Souza}, A. and {Doyon}, R. and {Dunn}, J. and {Egner}, S. and {Ehrenreich}, D. and {Faria}, J.~P. and {Ferruzzi}, D. and {Feruglio}, C. and {Fisher}, M. and {Fontana}, A. and {Frank}, B.~S. and {Fuesslein}, C. and {Fumagalli}, M. and {Fusco}, T. and {Fynbo}, J. and {Gabella}, O. and {Gaessler}, W. and {Gallo}, E. and {Gao}, X. and {Genolet}, L. and {Genoni}, M. and {Giacobbe}, P. and {Giro}, E. and {Gon{\c{c}}alves}, R.~S. and {Gonzalez}, O.~A. and {Gonz{\'a}lez-Hern{\'a}ndez}, J.~I. and {Gouvret}, C. and {Gracia T{\'e}mich}, F. and {Haehnelt}, M.~G. and {Haniff}, C. and {Hatzes}, A. and {Helled}, R. and {Hoeijmakers}, H.~J. and {Hughes}, I. and {Huke}, P. and {Ivanisenko}, Y. and {J{\"a}rvinen}, A.~S. and {J{\"a}rvinen}, S.~P. and {Kaminski}, A. and {Kern}, J. and {Knoche}, J. and {Kordt}, A. and {Korhonen}, H. and {Korn}, A.~J. and {Kouach}, D. and {Kowzan}, G. and {Kreidberg}, L. and {Landoni}, M. and {Lanotte}, A.~A. and {Lavail}, A. and {Lavie}, B. and {Lee}, D. and {Lehmitz}, M. and {Li}, J. and {Li}, W. and {Liske}, J. and {Lovis}, C. and {Lucatello}, S. and {Lunney}, D. and {MacIntosh}, M.~J. and {Madhusudhan}, N. and {Magrini}, L. and {Maiolino}, R. and {Maldonado}, J. and {Malo}, L. and {Man}, A.~W.~S. and {Marquart}, T. and {Marques}, C.~M.~J. and {Marques}, E.~L. and {Martinez}, P. and {Martins}, A. and {Martins}, C.~J.~A.~P. and {Martins}, J.~H.~C. and {Maslowski}, P. and {Mason}, C. and {Mason}, E. and {McCracken}, R.~A. and {Melo e Sousa}, M.~A.~F. and {Mergo}, P. and {Micela}, G. and {Milakovi{\'c}}, D. and {Molli{\`e}re}, P. and {Monteiro}, M.~A. and {Montgomery}, D. and {Mordasini}, C. and {Morin}, J. and {Mucciarelli}, A. and {Murphy}, M.~T. and {N'Diaye}, M. and {Nardetto}, N. and {Neichel}, B. and {Neri}, N. and {Niedzielski}, A.~T. and {Niemczura}, E. and {Nisini}, B. and {Nortmann}, L. and {Noterdaeme}, P. and {Nunes}, N.~J. and {Oggioni}, L. and {Olchewsky}, F. and {Oliva}, E. and {{\"O}nel}, H. and {Origlia}, L. and {{\"O}stlin}, G. and {Ouellette}, N.~N.-Q. and {Pall{\'e}}, E. and {Papaderos}, P. and {Pariani}, G. and {Pasquini}, L.},
        title = "{ANDES, the high resolution spectrograph for the ELT: science goals, project overview, and future developments}",
    booktitle = {Ground-based and Airborne Instrumentation for Astronomy X},
         year = 2024,
       editor = {{Bryant}, Julia J. and {Motohara}, Kentaro and {Vernet}, Jo{\"e}l. R.~D.},
       series = {Society of Photo-Optical Instrumentation Engineers (SPIE) Conference Series},
       volume = {13096},
        month = jul,
          eid = {1309613},
        pages = {1309613},
          doi = {10.1117/12.3017966},
archivePrefix = {arXiv},
       eprint = {2407.14601},
 primaryClass = {astro-ph.IM},
       adsurl = {https://ui.adsabs.harvard.edu/abs/2024SPIE13096E..13M}
}

@inproceedings{Fiorillo,
    author = "Fiorillo, Damiano F. G. and Lella, Alessandro and Raffelt, Georg G. and Selimovic, Nudzeim and Vitagliano, Edoardo",
    title = "{Neutron Star Bounds on Muonic Fifth Forces from Picometer to Meter Scales}",
    eprint = "2605.24094",
    archivePrefix = "arXiv",
    primaryClass = "hep-ph",
    month = "5",
    year = "2026"
}
\end{document}